\documentclass[letterpaper,11pt]{article}
\usepackage[letterpaper,margin=1in]{geometry}

\usepackage{tikz}
\usetikzlibrary{arrows.meta,positioning,calc,fit,backgrounds}
\usepackage{comment}
\usepackage{thm-restate}
\usepackage{amsmath}
\usepackage{amssymb}
\usepackage{amsthm}
\usepackage{graphicx}

\usepackage[hidelinks]{hyperref}

\hypersetup{
  pdftitle={Fitting Conjunctive Queries under Bag Semantics},
  pdfauthor={Pablo Barcel\'o, Matthias Lanzinger, Miguel Romero}
}

\newcommand{\A}{\mathbf{A}}
\newcommand{\B}{\mathbf{B}}
\newcommand{\C}{\mathbf{C}}

\newcommand{\K}{\mathbf{K}}
\newcommand{\FullSingleton}{\boldsymbol{\top}}
\newcommand{\U}{\mathbf{U}}
\newcommand{\N}{\mathbf{N}}
\newcommand{\Pp}{\mathbf{P}}
\newcommand{\wA}{\mathbb{A}}
\newcommand{\wB}{\mathbb{B}}
\newcommand{\wC}{\mathbb{C}}
\newcommand{\dE}{\mathcal{E}}
\newcommand{\sethom}{\operatorname{Hom}}
\newcommand{\nhom}{\operatorname{hom}}
\newcommand{\whom}{\operatorname{whom}}
\newcommand{\defcq}{\textnormal{:-}}
\newcommand{\weight}{\operatorname{weight}}
\newcommand{\cqfit}{\textsc{CQ-Fitting}}
\newcommand{\ucqfit}{\textsc{UCQ-Fitting}}
\newcommand{\bcqfit}{\textsc{BCQ-Fitting}}

\newcommand{\homcountreal}{\textsc{Hom-Count Realizability}}

\newcommand{\coNtwoEXP}{\textsf{coN2EXPTIME}}
\newcommand{\coNEXP}{\textsf{coNEXPTIME}}
\newcommand{\NtwoEXP}{\textsf{N2EXPTIME}}
\newcommand{\NEXP}{\textsf{NEXPTIME}}
\newcommand{\coNP}{\textsf{coNP}}
\newcommand{\NP}{\textsf{NP}}

\providecommand{\Description}[2][]{}

\theoremstyle{plain}
\newtheorem{theorem}{Theorem}[section]
\newtheorem{lemma}[theorem]{Lemma}
\newtheorem{proposition}[theorem]{Proposition}
\newtheorem{corollary}[theorem]{Corollary}

\theoremstyle{definition}

\newtheorem{example}[theorem]{Example}

\theoremstyle{remark}

\theoremstyle{plain}

\begin{document}

\title{Fitting Conjunctive Queries under Bag Semantics}

\author{
\begin{tabular}[t]{@{}c@{}}
Pablo Barcel\'o\\
{\small Pontifical Catholic University of Chile}\\
{\small\texttt{pbarcelo@uc.cl}}
\end{tabular}
\qquad
\begin{tabular}[t]{@{}c@{}}
Matthias Lanzinger\\
{\small Institute of Logic and Computation, TU Wien}\\
{\small\texttt{matthias.lanzinger@tuwien.ac.at}}
\end{tabular}
\\[2em]
Miguel Romero\\
{\small Pontifical Catholic University of Chile}\\
{\small\texttt{mgromero@uc.cl}}
}

\date{}
\maketitle

\begin{abstract}
The \emph{fitting} problem for database queries is a fundamental reverse engineering task: it asks whether given data examples can be explained by a query. This problem has been studied extensively for \emph{conjunctive queries} (CQs) under set semantics, whereas the case of \emph{bag semantics} remains much less understood. In this paper, we systematically study CQ-fitting under bag semantics, where examples specify the desired output multiplicities. We show that CQ-fitting is $\coNEXP$-complete when output multiplicities are encoded in unary and $\coNtwoEXP$-complete when they are encoded in binary. Thus, unary encoding preserves the complexity of the problem under set semantics, whereas binary encoding incurs an additional exponential. These results hold regardless of whether the input relations are sets (\emph{bag-set semantics}) or bags (\emph{bag-bag semantics}). We also study the size of fitting CQs when one exists. Finally, we consider the fitting problem for \emph{unions} of CQs (UCQs) and show that its complexity remains the same as in the CQ case.

Central to our approach is the \emph{homomorphism-count realizability problem}: given relational structures $\B_1,\dots,\B_n$ and counts $k_1,\dots,k_n$, decide whether there exists a relational structure $\A$ such that the number of homomorphisms from $\A$ to $\B_i$ is exactly $k_i$ for every $i$. We characterize realizability in terms of induced substructures of
suitable direct products and establish tight complexity bounds for
both unary and binary encodings of the counts. 
\end{abstract}

\section{Introduction}\label{sec:intro}

\paragraph{\bf Context.}

The \emph{fitting problem} for database queries asks for a query in a given query language that is consistent with a set of labeled data examples. In the basic version of the problem, the query must return every example labeled as positive and none of those labeled as negative. It is a long-standing topic in database research, most visibly in the \emph{query-by-example} paradigm: a user who cannot write the intended query, for lack of expertise or of familiarity with the schema, instead marks some tuples as wanted and others as unwanted, and the system proposes a query that agrees with these choices and that can be refined by supplying further examples. The case of conjunctive queries (CQs) has received particular attention~\cite{TranCP14,LiCM15,tenCateD15,BarceloR17,tenCateDFL23,weiss-pods17} (see~\cite{tenCateFJL23} for an overview), and the problem has also been investigated for SPARQL, for path queries over graph databases, and for tree patterns~\cite{ArenasDK16,BarceloR17,BonifatiCL15,CohenW16,NevenICDT2013}. 
The fitting problem is equally natural from a learning perspective. When a classifier is trained over relational data, its features can be defined by queries, so that feature engineering amounts to selecting suitable feature queries~\cite{KimelfeldR18,BarceloBDK21,AlexeCKT11}.

Most work on CQ fitting has focused on set semantics. Although some papers on query reverse engineering (see, e.g.,~\cite{TranCP14,LiCM15,wang2017}) consider \emph{bag semantics}, under which a tuple may occur more than once in a query answer, CQ fitting in this setting remains considerably less well understood from a theoretical perspective. This is a notable gap, since bag semantics is the default semantics of SQL and of practical database systems~\cite{ChaudhuriV93}: duplicates are retained unless their elimination is explicitly requested, and their number is precisely what aggregates such as \texttt{COUNT} and \texttt{SUM} depend on. 
Multiplicities are equally relevant from the learning perspective, as they turn a query from a Boolean feature into a numeric one, namely the number of times a tuple is returned.

Under bag semantics, negative examples retain their usual meaning: the tuple must not occur in the answer, or equivalently, must have multiplicity zero. Positive examples, however, admit two natural interpretations. Under set semantics, declaring a tuple $\bar{a}$ a positive example can only mean that the query returns $\bar{a}$, that is, that $\bar{a}$ appears at least once in the answer. Under bag semantics, in contrast, a positive example naturally comes with a multiplicity, and its intended meaning depends on the application: if $\bar{a}$ is a positive example with multiplicity $2$, this may mean that $\bar{a}$ must appear \emph{exactly} twice in the answer, for instance when the examples describe a query result that is to be reproduced faithfully, or that it must appear \emph{at least} twice, for instance when only part of the result is known.
We call these \emph{exact positive examples} and \emph{lower-bound positive examples}, respectively.
Rather than committing to one of these readings, we consider both types of positive examples.

\begin{example}
\label{ex:intro-fitting}
Consider the database $\B$ over the binary relation symbols $R$ and $S$
depicted in Figure~\ref{fig:intro-fitting}, with
$R^{\B}=\{(a,b),(a,c)\}$ and $S^{\B}=\{(b,d),(b,e),(c,d)\}$.
Consider three data examples: an exact positive example requiring that
$c$ occur exactly once in the output, a lower-bound positive example
requiring that $b$ occur at least once, and a negative example requiring
that $a$ not occur. We denote this set by $\{a=0,c=1,b\geq 1\}$ in
Figure~\ref{fig:intro-fitting}.
The CQ $q(y) \, \defcq \, R(x,y)\wedge S(y,z)$ fits these examples: it
returns $c$ once, $b$ twice, and never $a$.
In contrast, $\{a=0,c\geq 2,b=1\}$ has no fitting CQ, since every unary
CQ returns $b$ at least as often as $c$: the only tuples involving $c$
are $R(a,c)$ and $S(c,d)$, and $\B$ also contains $R(a,b)$ and $S(b,d)$.
\qed
\end{example}

\begin{figure}[t]
\centering
\begingroup
\centering
\begin{tikzpicture}[>=stealth,font=\footnotesize]
  \node[anchor=east,inner sep=0pt] at (-0.58,0) {Database $\B$:};
  \begin{scope}[every node/.style={circle,draw,inner sep=1pt,minimum size=11pt}]
    \node (a) at (0,0)       {$a$};
    \node (b) at (1.5,0.45)  {$b$};
    \node (c) at (1.5,-0.45) {$c$};
    \node (e) at (3,0.45)    {$e$};
    \node (d) at (3,-0.45)   {$d$};
  \end{scope}

  \draw[->,green!45!black] (a) -- node[above]       {$R$} (b);
  \draw[->,green!45!black] (a) -- node[below]       {$R$} (c);
  \draw[->,red!80!black]   (b) -- node[above]       {$S$} (e);
  \draw[->,red!80!black]   (b) -- node[above right] {$S$} (d);
  \draw[->,red!80!black]   (c) -- node[below]       {$S$} (d);

  \node[anchor=west,inner sep=0pt] at (4.5,0) {
    \begin{tabular}{@{}l@{\hspace{1.4em}}l@{}}
      \textbf{Data examples} & \textbf{Fitting CQ} \\[3pt]
      \hline
      \noalign{\vskip 3pt}
      \rule{0pt}{2.7ex}$a=0,\ c=1,\ b\geq 1$
        & $q(y)\, \defcq\, R(x,y) \land S(y,z)$ \\[7pt]
      $a=0,\ c\geq 2,\ b=1$
        & No fitting CQ
    \end{tabular}
  };
\end{tikzpicture}
\par
\endgroup
\caption{The database $\B$ over the binary signature $\{R,S\}$, and the sets of data examples $\{a=0, c=1, b\geq 1\}$ and $\{a=0, c\geq 2, b = 1\}$ from Example~\ref{ex:intro-fitting}.}
\label{fig:intro-fitting}
\end{figure}

\paragraph{\bf Contributions.} 

In this paper, we initiate a systematic study of query fitting under bag semantics. 
\begin{itemize} 
\item 
As our main contribution, we establish the exact complexity of the problem for CQs. In particular, we show that deciding whether there exists a CQ that fits a given collection of positive and negative examples is $\coNEXP$-complete when output multiplicities are encoded in unary and $\coNtwoEXP$-complete when they are encoded in binary. These results are independent of whether the input structures are sets or bags: they hold both under \emph{bag-set semantics}, where the input database is a set and query answers are bags, and under \emph{bag-bag semantics}, where input relations may themselves contain duplicates. Rather surprisingly, the unary bound matches the complexity of CQ fitting under set semantics~\cite{tenCateD15,Willard10}. Thus, incorporating multiplicity constraints preserves the complexity of the set-semantics problem when these multiplicities are given in unary, whereas binary encoding introduces an additional exponential. 

\item Under both bag-set and bag-bag semantics, we show tight
worst-case bounds on the minimum size of a fitting CQ when one exists.
The bound is single-exponential for unary encoding 
and double-exponential for binary encoding. The unary bound
matches the known single-exponential tight size bound under set semantics~\cite{tenCateD15,Willard10}.

\item 
We also extend our results to \emph{unions of conjunctive queries} (UCQs). Under both bag-set and bag-bag semantics, the UCQ fitting problem has the same complexity as for CQs: $\coNEXP$-complete in the unary case and $\coNtwoEXP$-complete in the binary case. This is in sharp contrast with the setting of set semantics, where considering UCQs lowers the complexity of fitting from $\coNEXP$-complete to $\coNP$-complete \cite{BarceloR17,tenCateDFL23}. 
\end{itemize}


\paragraph{\bf Techniques.}
Our approach builds on a problem we call
\emph{homomorphism-count realizability}: given relational structures $\B_1,\ldots,\B_n$ and nonnegative integers $k_1,\ldots,k_n$, decide whether there is a relational structure $\A$ with exactly $k_i$ homomorphisms to $\B_i$, for every $i\in [n]$. This problem underlies our results for bag-set and bag-bag semantics. 
It may also be of independent interest: a dual version has been studied for graphs under the name \emph{homomorphism reconstructibility}, where the sources are given and one seeks a common target~\cite{BokerHRSS26,GervensGHS26}. Our main technical contribution is to establish tight complexity bounds for homomorphism-count realizability under unary and binary encodings of the counts.

The key algorithmic result builds on the observation that whenever a realization exists, one can be found as an \emph{induced substructure} of a direct product in which each positive target is repeated according to its multiplicity. This product is exponential for unary counts and doubly exponential for binary ones, so guessing such a substructure and verifying its homomorphism counts places the problem in $\NEXP^\NP$ and $\NtwoEXP^\NP$, respectively.

\begin{figure}[t]
\centering
\begin{tikzpicture}[>=stealth,font=\footnotesize]
  \node at (0,1.65) {$\B$};
  \node[circle,draw,inner sep=1.5pt] (b0) at (-1,0) {$0$};
  \node[circle,draw,inner sep=1.5pt] (b1) at (0,0)  {$1$};
  \node[circle,draw,inner sep=1.5pt] (b2) at (1,0)  {$2$};

  \draw[->] (b0) -- (b1);
  \draw[->] (b1) -- (b2);
  \draw[->] (b0) to[bend left=35] (b2);

  \node at (4.6,1.65) {$\B\times\B$};
  \begin{scope}[xshift=4.6cm,x=1.5cm,y=1.1cm,
                every node/.style={draw,rounded corners=2pt,inner sep=2pt}]
    \node (p02) at (-1, 1) {$(0,2)$};
    \node (p12) at ( 0, 1) {$(1,2)$};
    \node[fill=green!20] (p22) at (1,1) {$(2,2)$};

    \node[fill=green!20] (p01) at (-1,0) {$(0,1)$};
    \node[fill=green!20] (p11) at ( 0,0) {$(1,1)$};
    \node (p21) at (1,0) {$(2,1)$};

    \node[fill=green!20] (p00) at (-1,-1) {$(0,0)$};
    \node (p10) at (0,-1) {$(1,0)$};
    \node (p20) at (1,-1) {$(2,0)$};

    \draw[->,gray] (p00) -- (p12);
    \draw[->,gray] (p00) -- (p21);
    \draw[->,gray] (p01) -- (p12);
    \draw[->,gray] (p10) -- (p21);
    \draw[->,gray] (p10) -- (p22);

    \draw[->,thick,green!45!black] (p00) -- (p11);
    \draw[->,thick,green!45!black] (p11) -- (p22);
    \draw[->,thick,green!45!black] (p00) to[out=12,in=248] (p22);
    \draw[->,thick,green!45!black] (p01) -- (p22);
  \end{scope}
\end{tikzpicture}
\caption{The relational structure $\B$ and its direct product $\B \times \B$ from
Example~\ref{ex:intro-hom-count}. The induced substructure $\A$, highlighted
in green, has precisely two homomorphisms to $\B$.}
\label{fig:intro-hom-count}
\end{figure}
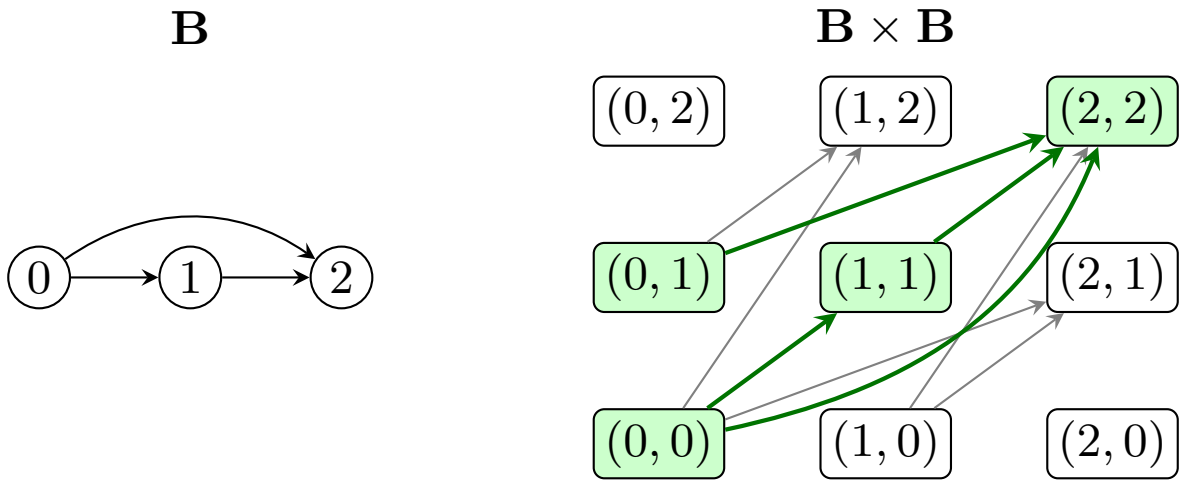

\begin{example}
\label{ex:intro-hom-count}
Let $\B$ be the transitive tournament on three vertices shown in
Figure~\ref{fig:intro-hom-count}. The instance $(\B,2)$ of $\homcountreal$
asks whether some structure $\A$ has exactly two homomorphisms to $\B$.
A natural first attempt is to look for $\A$ inside $\B$, but no induced
substructure of $\B$, including $\B$ itself, realizes the count $2$.
The prescribed multiplicity $2$ instead leads us to consider the product
$\B\times\B$. The full product has more than two homomorphisms to $\B$,
but its substructure $\A$ induced by $\{(0,0),(0,1),(1,1),(2,2)\}$ has
exactly two, given by the two coordinate projections. \qed
\end{example}

Surprisingly, we show that the aforementioned guessing step is not needed: the nondeterministic choice of a substructure can be replaced by a deterministic procedure, so that only universal checks remain. As a result, the problem is in $\coNEXP$ if multiplicities are given in unary, and in $\coNtwoEXP$ if they are given in binary. We further show that these bounds are optimal, that is, the problem is $\coNEXP$-complete in the unary case and $\coNtwoEXP$-complete in the binary case. Both the upper and the lower bounds are nontrivial, and they require substantial new ideas that go beyond the existing literature.

\paragraph{\bf Related work.} The fitting problem for CQs under bag semantics has been studied from a practical perspective in~\cite{TranCP14,LiCM15,wang2017}, which develop systems for finding queries that reproduce a prescribed output table exactly, including duplicate rows.
Deutch and Gilad~\cite{DeutchG19} study CQ fitting from provenance examples: given a database $I$ and a relation $R$, both annotated over a semiring $K$, is there a CQ $q$ such that $R \subseteq_K q(I)$, where containment is defined tuplewise by the natural order on $K$? For the counting semiring $\mathbb{Z}_{\geq 0}$, this amounts to fitting lower-bound positive examples. Their analysis focuses on provenance polynomials~\cite{GKT-provenance-pods07}, and their results and techniques differ from ours.

Böker et al.~\cite{BokerHRSS26} introduced homomorphism reconstructibility: given graphs $G_1,\dots,G_n$ and counts $k_1,\dots,k_n$, decide whether there is a graph $F$ with exactly $k_i$ homomorphisms from $G_i$ to $F$ for every $i$. Gervens et al.~\cite{GervensGHS26} show that this problem is $\NEXP$-complete for binary counts and $\Sigma_2^{p}$-complete for unary ones. Their techniques for reconstructing a common target differ substantially from ours for homomorphism-count realizability, where the goal is to find a common source.

\paragraph{\bf Organization of the paper.}
Basic definitions are provided in Section~\ref{sec:prelims}. Complexity upper bounds for bag-set semantics are presented in Section~\ref{sec:bag-set-upper}. Lower bounds appear in Section~\ref{sec:bag-set-lower}. In Section~\ref{sec:bag-bag}, we analyze the case of bag-bag semantics. Section~\ref{sec:ucqs} considers UCQs. Final remarks are presented in Section~\ref{sec:final}. Several proofs are relegated to the appendix. 
\section{Preliminaries}\label{sec:prelims}

We model databases as finite relational structures. 
We write $\mathbb{Z}_{\geq 0}$ and $\mathbb{Z}_{>0}$ for the sets of
nonnegative and positive integers, respectively. For each $n \in \mathbb{Z}_{>0}$, we write
$[n] = \{1,\dots,n\}$. The \emph{arity} of a tuple $\bar a=(a_1,\dots,a_n)$ is $n$, the number of its coordinates.

\paragraph{\bf Relational structures and homomorphisms.}

A \emph{relational signature} is a finite set $\sigma$ of \emph{relation symbols}, where each symbol $R\in\sigma$ has a positive integer $\mathrm{ar}(R)$ as its associated \emph{arity}. A \emph{relational structure} $\A$ over a relational signature $\sigma$ consists of a finite nonempty domain $A$ and a relation $R^{\A}\subseteq A^{\mathrm{ar}(R)}$ for every $R\in\sigma$. We typically denote relational structures by boldface letters $\A,\B,\C,\dots$ and their domains by the corresponding lightface letters $A,B,C,\dots$.

Given two relational structures $\A$ and $\B$ over the same signature $\sigma$, a \emph{homomorphism} from $\A$ to $\B$ is a function $h\colon A\to B$ such that $\bar{a}\in R^{\A}$ implies $h(\bar{a})\in R^{\B}$ for every $R\in\sigma$ and every tuple $\bar{a}\in A^{\mathrm{ar}(R)}$.\footnote{As usual, given a tuple $\bar{a}=(a_1,\dots,a_r)$, we define $h(\bar{a}):=(h(a_1),\dots,h(a_r))$.} We write $\A\to\B$ if there is a homomorphism from $\A$ to $\B$, and $\A\not\to\B$ otherwise. If $\A$ and $\B$ are defined over different signatures, then $\A\not\to\B$ by convention.

For tuples $\bar{a}\in A^{n}$ and $\bar{b}\in B^{n}$ of the same arity $n\geq 0$, we define
\[
  \sethom(\A,\B,\bar{a},\bar{b}) := \{h \mid h \text{ is a homomorphism from $\A$ to $\B$ with } h(\bar{a})=\bar{b}\}
\]
and let $\nhom(\A,\B,\bar{a},\bar{b}):=|\sethom(\A,\B,\bar{a},\bar{b})|$. When $n=0$, we simply write $\sethom(\A,\B)$ and $\nhom(\A,\B)$. 

\paragraph{\bf Disjoint unions, direct products, and connectivity.}

Let $\sigma$ be a relational signature. We write $\FullSingleton$ for the one-element structure over $\sigma$ (with domain $\{\top\}$) in which every relation is full, that is, $R^{\FullSingleton}=\{\top\}^{\mathrm{ar}(R)}$ for every $R\in\sigma$. Notice that $\nhom(\A,\FullSingleton)=1$ for every structure $\A$ over $\sigma$.

For structures $\B_1,\B_2$ over $\sigma$, their \emph{disjoint union} $\B_1\oplus\B_2$ has domain $B_1\mathbin{\dot\cup} B_2$ and relations $$R^{\B_1\oplus\B_2} \ = \ R^{\B_1}\cup R^{\B_2}.$$ Their \emph{direct product} $\B_1\times\B_2$ has domain $B_1\times B_2$, and $$\big((a_1,b_1),\dots,(a_r,b_r)\big)\in R^{\B_1\times\B_2} \quad \Longleftrightarrow \quad (a_1,\dots,a_r)\in R^{\B_1} \ \text{and} \ (b_1,\dots,b_r)\in R^{\B_2}.$$ 
For $r\in\mathbb{Z}_{>0}$, we write $\B^{\oplus r}$ and $\B^{\times r}$ for the $r$-fold disjoint union and direct product, and $\prod_{\alpha\in I}\B_\alpha$ for the direct product of a family $(\B_\alpha)_{\alpha\in I}$.

The \emph{Gaifman graph} of a structure $\A$ over $\sigma$ is the undirected graph on $A$ in which distinct $u,v\in A$ are adjacent iff they occur together in some tuple of some $R^{\A}$. We say that $\A$ is \emph{connected} if its Gaifman graph is; in particular, every one-element structure is connected. Every $\A$ decomposes uniquely (up to ordering) as $\A=\K_1\oplus\cdots\oplus\K_s$, where the \emph{connected components} $\K_1,\dots,\K_s$ are the substructures induced by the connected components of its Gaifman graph.

Three elementary counting identities follow from these definitions. 

\begin{proposition} 
For structures $\B,\B_1,\B_2,\A$ and a connected structure $\K$ over $\sigma$, with $\K_1,\dots,\K_s$ the connected components of $\A$, we have
\begin{align}
  \nhom(\A,\B_1\times\B_2) &= \nhom(\A,\B_1)\cdot \nhom(\A,\B_2), \label{eq:product}\\
  \nhom(\K,\B_1\oplus\B_2) &= \nhom(\K,\B_1)+\nhom(\K,\B_2), \label{eq:sum}\\
  \nhom(\A,\B) &= \prod_{j=1}^{s}\nhom(\K_j,\B). \label{eq:components}
\end{align}
\end{proposition} 

\paragraph{\bf Conjunctive queries (CQs) under bag-set semantics.}
A \emph{conjunctive query} (CQ) $q$ over a relational signature $\sigma$ is an expression of the form
\[
  q(\bar{x})\,\,\defcq\,\,\alpha_1\wedge\cdots\wedge\alpha_\ell,
\]
where $\ell\geq 1$ and each $\alpha_i$ is an \emph{atom} of the form $R(y_1,\dots,y_{\mathrm{ar}(R)})$ for some $R\in\sigma$ and variables $y_1,\dots,y_{\mathrm{ar}(R)}$. Here $\bar{x}=(x_1,\dots,x_m)$ is the tuple of \emph{free variables}, each of which must appear in some atom of $q$. The remaining variables are the \emph{existential variables}. When $\bar{x}$ is the empty tuple, we say that $q$ is a \emph{Boolean CQ}.

Let $q(\bar{x})$ be a CQ over a signature $\sigma$, where $\bar{x}=(x_1,\dots,x_m)$, and let $V$ be the set of variables appearing in $q$. The \emph{canonical relational structure} $\A_q$ of $q$ is the relational structure over $\sigma$ with domain $V$ such that, for every $R\in\sigma$ and every tuple $\bar{y}\in V^{\mathrm{ar}(R)}$, we have $$\bar{y}\in R^{\A_q} \quad  \Longleftrightarrow \quad \text{$R(\bar{y})$ is an atom of $q$.}$$ Given a relational structure $\B$ over $\sigma$, we define the \emph{evaluation of $q$ over $\B$ under bag-set semantics} to be the function $q^{\B}\colon B^m\to\mathbb{Z}_{\geq 0}$ such that 
\[
q^{\B}(\bar{b})=\nhom(\A_q,\B,\bar{x},\bar{b}),
 \ \ \ \text{for every $\bar{b}\in B^m$.}\]

\begin{example}
\label{ex:bag-semantics}
Consider the CQ $q(y)\,\,\defcq\,\,R(x,y)\wedge S(y,z)$ from Example~\ref{ex:intro-fitting}. Its canonical relational structure $\A_q$ has domain $\{x,y,z\}$ and relations $R^{\A_q}=\{(x,y)\}$ and $S^{\A_q}=\{(y,z)\}$.
Let $\B$ be the relational structure from Example~\ref{ex:intro-fitting}. 
By definition, $q^{\B}(b)$ is the number of homomorphisms from $\A_q$ to $\B$ that map $x$ to $b$. There are exactly two such homomorphisms, given by $(x,z)\mapsto(a,d)$ and $(x,z)\mapsto(a,e)$, so the answer $b$ has multiplicity $q^{\B}(b)=2$. Under set semantics, in contrast, we would only record that $b$ is an answer, that is, that at least one such homomorphism exists.\qed

\end{example}

 \paragraph{\bf Data examples and CQ-Fitting.}
 
A \emph{data example} is a tuple $(\B,\bar{b},\star,k)$, where $\B$ is a relational structure, $\bar b$ is a tuple of elements of $B$, $\star\in\{=,\geq\}$, and $k$ is a nonnegative integer. Its \emph{arity} is the arity of $\bar b$ and its \emph{signature} is that of $\B$. For arity $0$, we write $(\B,\star,k)$ instead of $(\B,(),\star,k)$. A CQ $q(\bar{x})$ \emph{fits} $(\B,\bar{b},\star,k)$ if $$\text{$\bar x$ and $\bar b$ have the same arity \ and \ $q^{\B}(\bar b) \star k$.}$$ 
It \emph{fits} a finite set of data examples $\dE$ if it fits every example in $\dE$.\footnote{We implicitly assume that all examples in $\dE$ have the same arity and signature.}

A data example $(\B,\bar{b},\star,k)$ is: 
\begin{itemize} 
\item 
a \emph{negative example} if $\star$ is $=$ and $k=0$; fitting it requires that $\bar{b}$ is \emph{not} in the query answer over $\B$;
\item a \emph{positive example} if $k>0$, which is \emph{exact} if $\star$ is $=$ and \emph{lower-bound} if $\star$ is $\geq$; fitting it requires that $\bar b$ occurs \emph{exactly} $k$ times in the answer over $\B$ in the first case and \emph{at least} $k$ times in the second.
\end{itemize} 

\begin{example}
\label{ex:cq-fitting}
Consider again the CQ $q(y)\,\,\defcq\,\,R(x,y)\wedge S(y,z)$ and the structure $\B$ from Example~\ref{ex:bag-semantics}.
The two sets of data examples from Example~\ref{ex:intro-fitting} are: 
\begin{itemize} 
\item $\dE=\{(\B,c,=,1), (\B,b,\geq,1), (\B,a,=,0)\}$, and 
\item $\dE'=\{(\B,b,=,1), (\B,c,\geq,2), (\B,a,=,0)\}$.
\end{itemize} 
The CQ $q$ fits $\dE$, as $q^{\B}(c)=1$, $q^{\B}(b)=2$ and $q^{\B}(a)=0$. So do $q'(x)\, \defcq\,  S(x,y)$ and $q''(y)\, \defcq\, R(x,y)$: in general, several non-equivalent CQs may fit a set of examples. However, as mentioned in Example~\ref{ex:intro-fitting}, no CQ fits $\dE'$. \qed
\end{example}

We can now formulate the CQ-fitting problem under bag-set semantics:

\medskip

\begin{center}
\fbox{\begin{tabular}{ll}
{\small PROBLEM} : & $\cqfit_{bs}$ \\
{\small INPUT} : & Finite sets $\dE^+$ and $\dE^{-}$ of positive and negative examples. \\
{\small QUESTION} : & Is there a CQ $q(\bar x)$ that fits $\dE^+$ and $\dE^{-}$?  
\end{tabular}}
\end{center}

\medskip

We denote by $\bcqfit_{bs}$ the restriction of $\cqfit_{bs}$ to
instances in which  every input example has arity $0$. In this case, the question is whether there exists a \emph{Boolean} CQ that fits all the input examples.
Also, we denote by $\bcqfit_{bs}^=$ the restriction of $\bcqfit_{bs}$ to instances 
in which every positive example is exact.

\begin{restatable}{proposition}{propfit}
\label{prop:red-cq-fit-bs}
There is a polynomial-time reduction $\Phi$ from $\cqfit_{bs}$ to $\bcqfit_{bs}^{=}$. Moreover, for every instance $(\dE^+,\dE^-)$ of $\cqfit_{bs}$ and every  Boolean CQ $q'$ that fits $\Phi(\dE^+,\dE^-)$, there is a CQ $q$ that fits $(\dE^+,\dE^-)$ whose size is bounded by the size of $q'$. 
\end{restatable}

The reduction first transforms $\cqfit_{bs}$ to $\bcqfit_{bs}$ and then, $\bcqfit_{bs}$ to $\bcqfit_{bs}^{=}$. The first part uses the standard idea of introducing a fresh unary relation symbol for each position in the tuple of free variables. The second reduction is more involved. We replace each lower-bound example $(\B_i,\geq,k_i)$ by an exact example $(\C_i,=,k_i)$. Given a CQ that meets all the lower bounds, we select exactly $k_i$ of its homomorphisms to each $\B_i$ and add atoms to the CQ so that only the selected homomorphisms extend to $\C_i$, each uniquely. See Appendix~\ref{app:prop-red-cq-fit-bs} for details. 

\paragraph{\bf Homomorphism-count realizability.} 

The following problem is central to our analysis:

\medskip

\begin{center}
\fbox{\begin{tabular}{ll}
{\small PROBLEM} : & $\homcountreal$ \\
{\small INPUT} : & Relational structures $\B_1,\dots,\B_n$ and nonnegative integers $k_1,\dots,k_n$.\\
{\small QUESTION} : & Is there a relational structure $\A$ such that $\nhom(\A,\B_i)=k_i$, for every $i \in [n]$ ?  
\end{tabular}}
\end{center}

\medskip


This problem is an equivalent formulation of $\bcqfit_{bs}^{=}$, with the only distinction that structures may contain isolated elements, whereas the canonical structure of a CQ contains none. This difference is unessential as the following proposition shows.

\begin{restatable}{proposition}{propcount}
\label{prop:equiv-hom-count-fitting}
\begin{enumerate}
\item There is a polynomial-time reduction $\Phi$ from $\bcqfit_{bs}^{=}$ to the problem $\homcountreal$.  Moreover, for each instance $(\dE^+,\dE^-)$ of $\bcqfit_{bs}^{=}$ and each structure $\A$ that realizes $\Phi(\dE^+,\dE^-)$,  there is a Boolean CQ $q$  that fits  $(\dE^+,\dE^-)$ whose size is bounded by the size of $\A$. 
\item There is a polynomial-time reduction $\Psi$ from $\homcountreal$ to
$\bcqfit_{bs}^{=}$ such that, for every input instance $I$, the instance $\Psi(I)$
contains as many data examples as there are structures in $I$.
Moreover, if a Boolean CQ $q$ fits $\Psi(I)$, then there is a
structure $\A$ that realizes $I$ whose size is bounded by the size of $q$.
\end{enumerate}
\end{restatable}

Thus,
tight bounds on the complexity of $\cqfit_{bs}$ and on the worst-case size
of a smallest fitting CQ follow from the corresponding bounds for
the problem 
$\homcountreal$. Hence, we focus on $\homcountreal$ in the next two sections\footnote{Throughout the paper, we encode relational structures by listing their domain elements and the tuples of each relation.}.


\section{Bag-set semantics: upper bounds}
\label{sec:bag-set-upper}

The aim of this section is to establish the following result:

\begin{theorem}
\label{theo:upper-bound-bagset}
$\homcountreal$ is in $\coNEXP$ when target counts are encoded in unary, and in $\coNtwoEXP$ when they are encoded in binary.
\end{theorem}

In view of Proposition~\ref{prop:red-cq-fit-bs} and item~(1) of Proposition~\ref{prop:equiv-hom-count-fitting}, we obtain:

\begin{corollary}
\label{coro:upper-bound-fitting-bs}
$\cqfit_{bs}$ is in $\coNEXP$ when target multiplicities are encoded in unary, and in $\coNtwoEXP$ when they are encoded in binary.
\end{corollary}

We prove both upper bounds in Theorem~\ref{theo:upper-bound-bagset}
using a single algorithm for solving 
the problem $\homcountreal$. We first characterize
realizability in terms of direct products. This characterization also
yields upper bounds on the size of a smallest realizing structure.
As a warm-up, we present the algorithm for instances of the form
$(\B,1)$, and later develop the core ideas for instances
of the form $(\B,k)$ with $k\geq 2$. Finally, we extend the algorithm
to multiple targets.

\subsection{Realizability and direct products}
\label{sec:real-products}

Given a relational structure $\B$ over signature $\sigma$  and a subset $X\subseteq B$, we denote by $\B[X]$  the \emph{induced substructure} of $\B$ on $X$, i.e., the structure over $\sigma$ with  domain $X$ and $\bar b\in R^{\B[X]}$ if and only if $\bar b\in R^{\B}$, for every $\bar{b}\in X^{\mathrm{ar}(R)}$ and every $R\in \sigma$.

Consider an instance $$I \ = \ 
\{(\B_1,k_1),\dots,(\B_n,k_n),(\N_1,0),\dots,(\N_p,0)\}$$ 
of $\homcountreal$, where $n>0$, $k_i>0$ for every $i\in [n]$ and $p\geq 0$.\footnote{We can assume w.l.o.g.\ that $n>0$, as the case $n=0$ is trivial.  An instance $I=\{(\N_1,0),\dots,(\N_p,0)\}$ is realizable iff it is realizable by the one-element full structure $\FullSingleton$ defined in Section~\ref{sec:prelims}.} We associate with $I$ the following product:
\[
\Pp \ := \ \prod_{i=1}^{n} \B_i^{\times k_i}
\]
Thus, $\Pp$ contains only targets with positive counts, with one copy of each $\B_i$ for each of the $k_i$ homomorphisms we seek to $\B_i$. For each $i\in[n]$ and $j\in [k_i]$, we denote by $\pi_{i,j}: P\to B_i$  the projection onto the $j$-th copy of $\B_i$. Clearly, each $\pi_{i,j}$ is a homomorphism from $\Pp$ to $\B_i$. The key property we establish below is that whenever $I$ is realizable, it is realized by an induced substructure of $\Pp$ whose homomorphisms to each $\B_i$ are precisely the corresponding
coordinate projections.

Let $X\subseteq P$ be nonempty. 
We say that $X$ is \emph{coordinate-separating} if:
$$
\text{
for every $i\in [n]$ and every $j\neq j'\in [k_i]$, there is a tuple $\bar t\in X$ with $\pi_{i,j}(\bar t)\neq \pi_{i,j'}(\bar t)$.}$$ 
In other words, for each $i\in[n]$,
the projections $\pi_{i,1},\dots,\pi_{i,k_i}$ remain pairwise
distinct when restricted to $X$.  
A coordinate-separating subset $X\subseteq P$ is \emph{good} if the following conditions hold: 
\begin{enumerate}
\item[(1)] $\sethom(\Pp[X],\B_i)=\{\pi_{i,1}|_X,\dots,\pi_{i,k_i}|_X\}$ for every $i\in [n]$, and
\item[(2)] $\Pp[X]\not\to \N_\ell$ for every $\ell\in [p]$. 
\end{enumerate}
Clearly, if $X$ is good, then $\Pp[X]$ realizes $I$. The following
proposition shows that whenever $I$ is realizable, such a good
subset exists.

\begin{proposition}
\label{prop:char-real-products}
The instance $I$ is realizable if and only if there is a good subset of $P$.
\end{proposition}
\begin{proof}
It remains to show the forward implication. Suppose that $\A$ is a
structure realizing $I$. In particular, for each $i\in[n]$, we have
$\sethom(\A,\B_i)=\{h_{i,1},\dots,h_{i,k_i}\}$. Consider the
homomorphism $h$ from $\A$ to $\Pp$ defined by
$h(a)=(h_{i,j}(a))_{i\in[n],\,j\in[k_i]}$ for every $a\in A$.
Let $X=h(A)\subseteq P$. Observe that
$h_{i,j}=\pi_{i,j}|_X\circ h$ for every $i\in[n]$ and $j\in[k_i]$.
Since the mappings $h_{i,1},\dots,h_{i,k_i}$ are pairwise distinct
for each $i\in[n]$, so are the restricted projections
$\pi_{i,1}|_X,\dots,\pi_{i,k_i}|_X$. Thus, $X$ is coordinate-separating.

We claim that $X$ is good. Condition~(2) follows directly from the
fact that $$\A\to\Pp[X] \ \text{and} \  \A\not\to\N_\ell, \ \text{for every $\ell\in [p]$.}$$ 
For condition~(1), take $i\in[n]$ and
$g\in\sethom(\Pp[X],\B_i)$. The composition $g\circ h$ is a
homomorphism from $\A$ to $\B_i$, and hence
$$g\circ h=h_{i,j} \ = \ \pi_{i,j}|_X\circ h, \ \ \text{for some $j\in[k_i]$.}$$
Since $h$ maps $A$ onto $X$, it follows that $g=\pi_{i,j}|_X$.
Thus, $X$ is good.
\end{proof}

\begin{example}
\label{ex:good-set}
Let $(\B,2)$ be the realizable instance from Example~\ref{ex:intro-hom-count}, where $\B$ is the transitive tournament of size $3$. The product $\Pp = \B^{\times 2} = \B\times \B$ is depicted in Figure~\ref{fig:intro-hom-count}. The subset $$X \ = \ \{(0,0), (0,1), (1,1), (2,2)\}$$ is good: it is coordinate-separating as $(0,1)\in X$ and $\sethom(\Pp[X],\B) = \{\pi_1|_X, \pi_2|_X\}$ holds.\qed
\end{example}

\paragraph{\bf Size bounds.}

It follows from Proposition~\ref{prop:char-real-products} that if an instance $I$ is realizable, then it is realizable by a structure whose size is bounded by the size of the product $\Pp$. The domain of $\Pp$ has size at most $b^K$, where $b=\max\{|B_i|\mid i\in [n]\}$ and $K=\sum_{i=1}^n k_i$. Thus, the size of $\Pp$ is at most exponential for unary counts, and at most doubly exponential for binary counts. Together with Proposition~\ref{prop:red-cq-fit-bs} and
item~(1) of Proposition~\ref{prop:equiv-hom-count-fitting}, we obtain the following result.

\begin{corollary}
\label{coro:bs-size-upper}
Every realizable instance of $\homcountreal$ has a realizing structure
of at most exponential size for unary counts and at most doubly
exponential size for binary counts. The same bounds hold for the size
of a smallest fitting CQ for every solvable instance of $\cqfit_{bs}$.
\end{corollary}

Proposition~\ref{prop:char-real-products} suggests a simple algorithm. Guess
a nonempty coordinate-separating set $X\subseteq P$ and use an $\NP$
oracle to check whether some target admits a homomorphism from
$\Pp[X]$ other than the prescribed projections. This gives the
upper bounds $\NEXP^{\NP}$ and $\NtwoEXP^{\NP}$, respectively.
To obtain Theorem~\ref{theo:upper-bound-bagset}, we show how to certify
that \emph{no} good subset exists.

\subsection{Warm-up: a single target with $k=1$}
\label{sec:alg-one-structure-k1}

Consider an instance $(\B,1)$ of $\homcountreal$. In this case,
$\Pp=\B$ and the only projection is the identity. Thus, a nonempty
subset $X\subseteq B$ is good if and only if every homomorphism
from $\B[X]$ to $\B$ fixes every element of $X$.

This observation suggests a simple elimination procedure. Suppose
that we find a homomorphism $g$ from $\B$ to $\B$ that moves some
element $b\in B$, i.e., $g(b)\neq b$. Then $b$ cannot belong to
any good subset $X$ of $B$, as otherwise $g|_X$ would be a
homomorphism from $\B[X]$ to $\B$ moving $b$. We can therefore
safely eliminate all elements moved by $g$ and repeat the argument
on the remaining set. 
If at some point the remaining set $Z$ is
nonempty and no homomorphism from $\B[Z]$ to $\B$ moves any
element of $Z$, then $Z$ itself is good.
If we manage to eliminate all elements,
we obtain a certificate of nonrealizability.

Formally, an \emph{elimination order} for $\B$ is a sequence of
mappings $g_1,\dots,g_m$, with $m\geq 1$, such that, starting
with $Z_1=B$, for every $i\in[m]$,
\[
g_i\in\sethom(\B[Z_i],\B), 
\qquad \qquad
Z_{i+1}:=\{b\in Z_i\mid g_i(b)=b\}\subsetneq Z_i,
\qquad \text{and} \qquad Z_{m+1}=\emptyset. \]

\begin{restatable}{proposition}{propkone}
\label{prop:elimination-one-structure-k1}
The instance $(\B,1)$ is not realizable if and only if $\B$ admits an elimination order.
\end{restatable}

See Appendix~\ref{app:elimination-one-structure-k1} for a complete proof. Since every elimination
order has length at most $|B|$ and can be guessed and verified
in polynomial time, we obtain a $\coNP$ upper bound for this case.

\subsection{The core: a single target with $k\geq 2$}
\label{sec:alg-one-structure-kgeq2}

Consider now an instance $(\B,k)$ of $\homcountreal$, with
$k\geq 2$. In this case, $\Pp=\B^{\times k}$. We write $\pi_1,\dots,\pi_k$ for the coordinate projections.  
Suppose that we find a homomorphism $g$ from $\Pp$ to $\B$
that is not a coordinate projection. If $X\subseteq B^k$ is
good, then $g$ must agree with some projection on $X$.
But \emph{which} projection? In the case $k=1$, the only
possibility was the identity. Here, if we knew that
$g|_X=\pi_j|_X$, we could safely eliminate every tuple
$\bar t\in B^k$ such that $g(\bar t)\neq\pi_j(\bar t)$. The difficulty is that different good subsets $X$ may require different choices of $j$.

The key idea is to fix a ``guard'' coordinate-separating subset
$S\subseteq B^k$ and restrict our attention to good subsets
containing $S$. To see why this
helps, suppose that $g$ agrees with $\pi_j$ on one such subset
$X$ and with $\pi_{j'}$ on another such subset $X'$.
Since $S\subseteq X\cap X'$, we have $\pi_j|_S=g|_S=\pi_{j'}|_S$.
As $S$ is coordinate-separating, it follows that $j=j'$.
Thus, the choice of projection is uniquely determined by the
values of $g$ on the guard $S$, independently of the choice of $X$. Moreover, if $g$ disagrees with every projection on $S$, we
can immediately conclude that no good subset contains $S$. 
Thus, by fixing a guard $S$, we can adapt the elimination procedure
of Section~\ref{sec:alg-one-structure-k1} to certify that no good
subset containing $S$ exists.

Formally, let $S\subseteq B^k$ be coordinate-separating.
An \emph{$S$-elimination order} for $(\B,k)$ is a sequence of
mappings $g_1,\dots,g_m$, with $m\geq 1$, such that, starting
with $Z_1=B^k$, for every $i\in[m]$,
\begin{enumerate}
\item[(1)] $g_i\in\sethom(\Pp[Z_i],\B)$, and
\item[(2)] if $i<m$, then $g_i|_S=\pi_j|_S$ for some $j\in[k]$
and $Z_{i+1}:=\{\bar t\in Z_i\mid g_i(\bar t)=\pi_j(\bar t)\}\subsetneq Z_i$.
\end{enumerate}
Moreover, we require that $g_m|_S\notin\{\pi_1|_S,\dots,\pi_k|_S\}$.

Observe that every elimination step preserves $S$. Since $S$
is nonempty, we can no longer eliminate all tuples as in the
case $k=1$. Instead, the last homomorphism $g_m$ witnesses that no
 good subset contains $S$.

\begin{restatable}{proposition}{propkgeqtwo}
\label{prop:elimination-one-structure-kgeq2}
Let $S\subseteq B^k$ be coordinate-separating. There is no good
subset of $B^k$ containing $S$ if and only if there exists an
$S$-elimination order for $(\B,k)$.
\end{restatable}

The proof follows the same reasoning as that of
Proposition~\ref{prop:elimination-one-structure-k1} and is given in Appendix~\ref{app:elimination-one-structure-kgeq2}.

\begin{example}
\label{ex:elimination}
Consider again the instance $(\B,2)$ from
Example~\ref{ex:good-set}. Let $S=\{(0,1)\}$ and consider the
mapping $g$ that agrees with $\pi_2$ everywhere except at
$(0,1)$, where it takes the value $0$. Since $(0,1)$ has no
incoming arcs in $\Pp$, $g$ is a homomorphism from $\Pp$ to
$\B$. As $g|_S=\pi_1|_S$, a single elimination step leaves
precisely the good subset $$\{\bar t\in B^2\mid g(\bar t) \ = \ \pi_1(\bar t)\}=\{(0,0),(0,1),(1,1),(2,2)\}$$ highlighted in green in Figure~\ref{fig:intro-hom-count}.
Consider now $S=\{(0,2)\}$. Since $(0,2)$ is isolated in
$\Pp$, changing its image under $\pi_1$ to $1$ yields a
homomorphism that disagrees with both projections on $S$.
This gives an $S$-elimination order of length one, certifying
that no good subset contains $(0,2)$. \qed
\end{example}

The final observation is that we can restrict our attention to
small guards. Indeed, every good subset $X\subseteq B^k$ contains
a coordinate-separating set of size at most $\binom{k}{2}$, since for each $j\neq j'\in[k] $ it suffices to select one tuple $\bar{t}\in X$ such that $\pi_j(\bar{t})\neq \pi_{j'}(\bar t)$. 
Thus, by Propositions~\ref{prop:char-real-products}
and~\ref{prop:elimination-one-structure-kgeq2}, we obtain the following characterization.

\begin{corollary}
\label{coro:elim-k}
The instance $(\B,k)$ is not realizable if and only if every
coordinate-separating set $S\subseteq B^k$ of size at most $\binom{k}{2}$ admits an $S$-elimination order.
\end{corollary}

This yields our desired upper bounds. 
To certify nonrealizability, guess and verify an
$S$-elimination order for every guard $S$ with
$|S|\leq\binom{k}{2}$. Both the number of such guards and the
size of each elimination order are at most exponential for unary $k$ and doubly exponential for binary $k$. Thus, we obtain the upper bounds $\coNEXP$ and $\coNtwoEXP$, respectively.

\subsection{The general algorithm}
\label{sec:alg-general}

The extension to the general case is now straightforward. Consider an arbitrary instance $I$ of $\homcountreal$, as in Section~\ref{sec:real-products}. For simplicity, we assume that $k_i\geq 2$ for some $i\in[n]$. The case in which all positive
counts are $1$ can be easily handled by adapting the algorithm in
Section~\ref{sec:alg-one-structure-k1} (see Appendix~\ref{app:sec-alg-general}).

We proceed as in Section~\ref{sec:alg-one-structure-kgeq2},
considering guards $S$ of size at most $\sum_{i=1}^n\binom{k_i}{2}>0$. An $S$-elimination order now consists of a sequence of pairs $(i,g)$, where $i\in[n]$ identifies a positive target $\B_i$
and $g$ is a homomorphism from the current induced substructure
$\Pp[Z]$ to $\B_i$. Each elimination step proceeds as before,
using the projections $\pi_{i,1},\dots,\pi_{i,k_i}$. We also
allow an additional termination condition: an elimination order
may end with a homomorphism from $\Pp[Z]$ to any negative target
$\N_\ell$, since no subset of $Z$ can then be good.

Proposition~\ref{prop:elimination-one-structure-kgeq2} and Corollary~\ref{coro:elim-k} extend directly to this setting. The same complexity analysis as in Section~\ref{sec:alg-one-structure-kgeq2} yields
Theorem~\ref{theo:upper-bound-bagset}. See Appendix~\ref{app:sec-alg-general}
for details.
\section{Bag-set semantics: lower bounds}\label{sec:bag-set-lower}

\begingroup
\newcommand{\bits}{\{0,1\}}
\newcommand{\Loc}{\mathbf{Loc}}
\newcommand{\Grid}{\mathbf{Grid}_n}
\newcommand{\Tile}{\mathbf{Tile}}
\newcommand{\MarkerChoice}{\mathbf{MarkerChoice}}
\newcommand{\EmptyMarker}{\mathbf{EmptyMarker}}
\newcommand{\Agreement}{\mathbf{Agreement}}
\newcommand{\AgreementPlus}{\mathbf{Agreement}^{+}}
\newcommand{\CG}{\mathbf{CG}}
\newcommand{\Target}{\mathbf{Target}}

We now establish matching complexity lower bounds for $\homcountreal$.  
Inspired by the proof of ten Cate and Dalmau~\cite{tenCateD15} for the Boolean setting, we reduce from a tiling problem, although with substantial additional machinery to control the counting aspect. This section states the results and outlines the reduction and its main new ideas; all proofs are given in Appendix~\ref{app:bag-set-lower}.

\subsection{Main Results and Overview of the Reduction}

We focus on the \emph{single-target} restriction of $\homcountreal$: given a  relational structure $\B$ and a positive integer $k$, decide whether there is a relational structure $\A$ such that $\nhom(\A,\B)=k$.

\begin{restatable}{theorem}{thmmain}\label{thm:main}
$\homcountreal$ is $\coNEXP$-hard when target counts are encoded in unary and $\coNtwoEXP$-hard when they are encoded in binary. 
Both bounds hold even for a single target structure of maximum relation arity three.
\end{restatable}


As a direct consequence of item~(2) of Proposition~\ref{prop:equiv-hom-count-fitting}, we obtain the following result. 

\begin{corollary}\label{cor:fitting-lower}
$\bcqfit_{bs}^{=}$ (and hence $\cqfit_{bs}$) is $\coNEXP$-hard when output multiplicities are encoded in unary and $\coNtwoEXP$-hard when they are encoded in binary, even for instances consisting of a single exact positive example of maximum relation arity three. 
\end{corollary}

Our reduction for both lower bounds in Theorem~\ref{thm:main} is from the complement of torus tiling, which is standard grid tiling with wrap-around boundaries. A \emph{tiling system} is a triple $\Delta=(\Theta,H,V)$, where $\Theta$ is a finite nonempty set of tiles and $H,V\subseteq\Theta^2$ are horizontal and vertical compatibility relations. Given $N\ge 2$, a \emph{$\Delta$-tiling of the torus} $(\mathbb{Z}/N\mathbb{Z})^2$ is a map $\tau\colon(\mathbb{Z}/N\mathbb{Z})^2\to\Theta$ such that
\[
  (\tau(x,y),\tau(x+1,y))\in H \quad\text{and}\quad (\tau(x,y),\tau(x,y+1))\in V \qquad \text{for all $x,y\in\mathbb{Z}/N\mathbb{Z}$,}
\]
with addition modulo $N$. The corresponding lower bounds for this tiling problem are known in the literature.

\begin{proposition}[\cite{Stietel2023}]
\label{lem:source-scales}
Given a tiling system $\Delta$ and a unary integer $m\ge 8$, deciding whether $\Delta$ tiles the torus of side $2^m$ is $\NEXP$-hard even when $m$ is a power of two. For a torus of side $2^{2^m}$, the problem is $\NtwoEXP$-hard.
\end{proposition}

Fix a tiling system $\Delta=(\Theta,H,V)$ and an integer $n\ge 3$, and set
\[
  I:=\bits^n, \qquad M:=|I|=2^n, \qquad N:=2^M=2^{2^n}.
\]
In Proposition~\ref{lem:source-scales}, taking $n=\log_2 m\ge 3$ (an integer, as $m\ge 8$ is a power of two) gives $M=m$ and side length $N=2^m$ for the unary $\coNEXP$ case, whereas taking $n=m$ gives side length $N=2^{2^m}$ for the binary $\coNtwoEXP$ case. From $(\Delta,n)$, our reduction constructs in time $\mathrm{poly}(|\Theta|+n)$ a single target $\Target$ of maximum arity three and an integer $k_n=\Theta(n^2 4^n)$ such that
\begin{equation}\label{eq:main-equiv}
  \Delta\text{ does not tile the }N\times N\text{ torus}
  \quad\Longleftrightarrow\quad
  \exists\A\;\nhom(\A,\Target)=k_n.
\end{equation}
Note that $k_n$ is polynomial in $m$ when $n=\log_2 m$, and has binary length $O(m)$ when $n=m$.

Our starting point is the product-homomorphism encoding used for CQ fitting under set semantics \cite{Willard10,tenCateD15}. To encode the $N\times N$ torus (whose coordinates have $M$ bits), this blueprint uses $M$ explicit positive examples $\Loc_\alpha$, one for each bit position $\alpha\in I$. Their direct product $\Grid:=\prod_{\alpha\in I}\Loc_\alpha$ represents the torus, while a negative example $\Tile$ satisfies $\Grid\to\Tile$ if and only if $\Delta$ tiles the torus.
Adapting this blueprint to single-target exact counting and binary counts requires three new ingredients:
\begin{enumerate}
\item \emph{Implicit exponential-factor grid.} To reach side length $N=2^{2^m}$ in the binary case ($n=m$), the torus requires $M=2^n$ bit positions, which is exponential in the input. As the reduction must remain polynomial, we can neither list $M$ explicit factors $\Loc_\alpha$ nor allocate $M$ carry relations as in~\cite{tenCateD15}. Instead, all $2^n$ factors specialize a single template $\Loc$ using $n$ unary \emph{marker} predicates $P_1,\dots,P_n$, where $\Loc_\alpha$ restricts each $P_i$ to the bit $\alpha_i$. Carry positions are represented inside $\Grid$ by \emph{comparison elements} along a tree of depth $n$. Thus $\Grid$ is never constructed and serves only as a reference object (Appendices~\ref{app:sec:grid-product} and~\ref{app:sec:tiling-target}).
\item \emph{Strong rigidity for exact counting.} Since $\Grid = \prod_{\alpha\in I}\Loc_\alpha$ and each $\Loc_\alpha$ specializes $\Loc$, there are always the $M$ canonical coordinate projections $\pi_\alpha\colon \Grid\to\Loc$, one for each $\alpha\in I$. Under set semantics, additional homomorphisms $\Grid\to\Loc$ are harmless, since only existence matters. Under bag-set semantics, however, when $\Delta$ does not tile we need $\Grid$ to realize $k_n$ \emph{exactly}, and any extra homomorphism $\Grid\to\Loc$ would inflate $\nhom(\Grid,\Target)$ above $k_n$. We therefore equip $\Loc$ with a \emph{strongly rigid relation}, which exists by a classic result of Rosenberg~\cite{Rosenberg1973}; this eliminates all homomorphisms $\Grid\to\Loc$ other than the $M$ coordinate projections.
\item \emph{Single-count algebraic compression.} Rather than using a separate positive example for each $\Loc_\alpha$ and a negative example for $\Tile$, we combine gadgets built from $\Loc$ and $\Tile$ into the single target $\Target$, so that every structure $\A$ with $\nhom(\A,\Target)=k_n$ satisfies three invariants:
\textbf{(C1)}~$\A$ is connected (via a parity constraint on the number of its connected components), ensuring that disjoint unions in the gadget behave additively and thus enabling the counting arguments for~(C2) and~(C3);
\textbf{(C2)}~$\nhom(\A,\Loc_\alpha)=1$ for every $\alpha\in I$ (via a second-moment counting argument); and
\textbf{(C3)}~$\nhom(\A,\Tile)=0$, that is, $\A\not\to\Tile$.
The details are given in Appendix~\ref{app:sec:counting-gadget}.
\end{enumerate}

Together, these ingredients yield~\eqref{eq:main-equiv}. By~(C2), the homomorphisms from a realizing structure $\A$ to the factors $\Loc_\alpha$ bundle into a homomorphism $\A\to\Grid$. Hence, if $\Delta$ tiles the torus, then $\A\to\Grid\to\Tile$, contradicting~(C3), so no structure realizes $k_n$. Conversely, if $\Delta$ does not tile the torus, then $\Grid\not\to\Tile$, and strong rigidity ensures that $\Grid$ has no homomorphisms to $\Loc$ beyond the $M$ projections, from which we obtain $\nhom(\Grid,\Target)=k_n$. Since $\Target$ and $k_n$ are computable in time $\mathrm{poly}(|\Theta|+n)$, Proposition~\ref{lem:source-scales} then yields Theorem~\ref{thm:main}.

\subsection{Size Lower Bounds for Fitting Queries}\label{sec:main-query-size}

The same reduction establishes tight lower bounds on the minimum size of a realizing structure and, by item~(2) of Proposition~\ref{prop:equiv-hom-count-fitting}, on that of a fitting CQ, matching the upper bounds of Section~\ref{sec:bag-set-upper}.

\begin{corollary}\label{cor:large-realizers}
There is an infinite family of realizable single-target $\homcountreal$ instances (and solvable $\bcqfit_{bs}^{=}$ instances consisting of a single exact positive example), over signatures of maximum relation arity three, for which every realizing structure (and every fitting CQ) has size at least exponential in the instance size when output multiplicities are encoded in unary, and at least doubly exponential in the instance size when they are encoded in binary.
\end{corollary}

\begin{proof}[Proof sketch]
Apply the reduction for $n\ge 3$ ($M=2^n$, $N=2^M$) to the three-tile system $\Delta_3=(\mathbb{Z}/3\mathbb{Z},H,V)$ with $H=\{(t,t+1\bmod 3)\mid t\in\mathbb{Z}/3\mathbb{Z}\}$ and $V=(\mathbb{Z}/3\mathbb{Z})^2$. Because $3\nmid N$, no horizontal $N$-cycle can advance by $1\bmod 3$ at each step, so $\Delta_3$ does not tile the $N\times N$ torus. By~\eqref{eq:main-equiv} and the discussion above, $(\Target,k_n)$ is realized by $\Grid$, 
with $|\Target|=\Theta(n^4)$ and $k_n=\Theta(n^2 4^n)$.

Let $\A$ be any realization of $(\Target,k_n)$. Invariants~(C2) and~(C3) give a homomorphism $f\colon\A\to\Grid$ and $\A\not\to\Tile$. If $|A|<N$, then $f(A)$ misses all elements of $\Grid$ representing some torus column $j\in\{0,\dots,N-1\}$. Deleting column $j$ breaks every horizontal $N$-cycle into a directed path of $N-1$ columns, which \emph{can} be $3$-colored along $H$ by $0,1,2,0,\dots$. As verified in Appendix~\ref{app:sec:realizing-query-size} (Figure~\ref{app:fig:torus-coloring}), extending this coloring to the remaining elements of $\Grid$ yields a homomorphism from the surviving induced substructure to $\Tile$, and hence $\A\to\Tile$ by composition, a contradiction. Thus $|A|\ge N=2^{2^n}$. 
Writing $L$ for the size of the instance $(\Target,k_n)$, we have $L=\mathrm{poly}(n)$ in binary, giving witness size $2^{2^{\Omega(L^c)}}$ for a constant $c>0$, and $L=\Theta(n^2 4^n)$ in unary, giving witness size $2^{\Omega(\sqrt{L}/\log L)}$.
\end{proof}
\endgroup
\section{Bag-bag Semantics}
\label{sec:bag-bag}

In this section, we extend our results for bag-set semantics to the setting of bag-bag semantics. 

\paragraph{\bf Weighted structures.} 

A \emph{weighted structure} $\wA$ over a relational signature $\sigma$ consists of a finite nonempty domain $A$ and a function $R^{\wA}\colon A^{\mathrm{ar}(R)}\to\mathbb{Z}_{\geq 0}$ for every $R\in\sigma$. Intuitively, the weight $R^{\wA}(\bar{a})$ corresponds to the \emph{multiplicity} of the tuple $\bar{a}$ in $R^{\wA}$. The \emph{support} of $\wA$ is the relational structure $\A$ over $\sigma$ with the same domain $A$ such that $\bar{a}\in R^{\A}$ if and only if $R^{\wA}(\bar{a})>0$, for every $R\in\sigma$ and every tuple $\bar{a}\in A^{\mathrm{ar}(R)}$. We denote weighted structures by $\wA,\wB,\wC,\dots$ and their supports by the corresponding boldface letters $\A,\B,\C,\dots$. 

Let $\wA$ and $\wB$ be weighted structures over a signature $\sigma$. A \emph{homomorphism} from $\wA$ to $\wB$ is simply a homomorphism from $\A$ to $\B$. As in the case of relational structures, we write $\sethom(\wA,\wB)$ for the set of homomorphisms from $\wA$ to $\wB$. The \emph{weight} of a homomorphism $h\colon A\to B$ from $\wA$ to $\wB$ is: 
\[
  \weight_{\wA,\wB}(h) \ := \ \prod_{R\in\sigma} \prod_{\bar{a}\in R^{\A}} \bigl(R^{\wB}(h(\bar{a}))\bigr)^{R^{\wA}(\bar{a})}.
\]
Intuitively, we can view $R^{\wA}$ as containing $R^{\wA}(\bar{a})$ distinct copies of each tuple $\bar{a}$, and similarly for $\wB$. The weight of $h$ is then the number of ways of extending $h$ to these copies: each of the $R^{\wA}(\bar{a})$ copies of $\bar{a}$ can be mapped independently to any of the $R^{\wB}(h(\bar{a}))$ copies of $h(\bar{a})$. 

For tuples $\bar{a}\in A^{n}$ and $\bar{b}\in B^{n}$ of the same arity $n\geq 0$, we let $\sethom(\wA,\wB,\bar{a},\bar{b}):=\{h\in\sethom(\wA,\wB)\mid h(\bar{a})=\bar{b}\}$ and define
\[
  \whom(\wA,\wB,\bar{a},\bar{b}) \ := \  \sum_{h\in\sethom(\wA,\wB,\bar{a},\bar{b})} \weight_{\wA,\wB}(h).
\]
When $n=0$, we simply write $\whom(\wA,\wB)$; that is, $\whom(\wA,\wB)=\sum_{h\in\sethom(\wA,\wB)}\weight_{\wA,\wB}(h)$.

\paragraph{\bf CQs under bag-bag semantics.} 

Let $q(\bar{x})$ be a CQ over a signature $\sigma$, where $\bar{x}=(x_1,\dots,x_m)$, and let $V$ be the set of variables appearing in $q$. The \emph{canonical weighted structure} $\wA_q$ of $q$ is the weighted structure over $\sigma$ with domain $V$ such that, for every $R\in\sigma$ and every tuple $\bar{y}\in V^{\mathrm{ar}(R)}$,
\[
  R^{\wA_q}(\bar{y}) \ = \ \text{the number of occurrences of the atom $R(\bar{y})$ in $q$}.
\]
Given a weighted structure $\wB$ over $\sigma$, the \emph{evaluation of $q$ over $\wB$ under bag-bag semantics} is the function $q^{\wB}\colon B^m\to\mathbb{Z}_{\geq 0}$ defined by $q^{\wB}(\bar{b}):=\whom(\wA_q,\wB,\bar{x},\bar{b})$ for every $\bar{b}\in B^m$. 


Bag-set semantics is a particular case of bag-bag semantics, as relational structures correspond to structures with weights in $\{0,1\}$. In the latter case, homomorphisms have weights $1$ and hence $\whom(\wA_q,\wB,\bar{x},\bar{b}) = \nhom(\A_q,\B,\bar{x},\bar{b})$.

\begin{example}
\label{ex:bag-bag-semantics}
Take the CQ $q(y)\,\,\defcq\,\,R(x,y)\wedge S(y,z)$ and structure $\B$  from Example~\ref{ex:bag-semantics}. The domain of $\B$ is $\{a,b,c,d,e\}$ and its relations are $R^{\B} = \{(a,b),\,(a,c)\}$ and $S^{\B} = \{(b,d),\,(b,e),\,(c,d)\}$. Under bag-set semantics, we obtain $q^{\B}(b) = 2$ due to the two homomorphisms $(x,z)\mapsto(a,d)$ and $(x,z)\mapsto(a,e)$.  Let $\wB$ be the weighted structure with support $\B$ whose nonzero weights are
\[
  R^{\wB}\colon\ (a,b)\mapsto 2,\ \ (a,c)\mapsto 1
  \qquad\text{and}\qquad
  S^{\wB}\colon\ (b,d)\mapsto 1,\ \ (b,e)\mapsto 3,\ \ (c,d)\mapsto 2.
\]
Since each atom occurs once in $q$, the weight of a homomorphism $h$ from $\wA_q$ to $\wB$ is the product $R^{\wB}(h(x),h(y))\cdot S^{\wB}(h(y),h(z))$ of the weights of the tuples it uses. Summing over the two homomorphisms above, we obtain
$q^{\wB}(b) = 2\cdot 1 + 2\cdot 3 = 8$. 
Consider now the CQ $p(y)\,\,\defcq\,\, R(x,y)\wedge R(x,y)\wedge S(y,z)$.
Under bag-set semantics, the repetition is immaterial: since $\A_{q}=\A_{p}$, we have $q^{\B}(b)=p^{\B}(b)=2$. Under bag-bag semantics, we have $p^{\wB}(b) = 2^2\cdot 1 + 2^2\cdot 3 = 16$. \qed
\end{example}

\paragraph{\bf The complexity of CQ-fitting under bag-bag semantics.} 

A \emph{weighted data example} is a tuple $(\wB,\bar b, \star, k)$, defined as a data example except that $\wB$ is a weighted structure. A CQ $q(\bar x)$ fits $(\wB,\bar b, \star, k)$ if 
$\bar x$ and $\bar b$ have the same arity and $q^{\wB}(\bar b) \star k$. The CQ $q(\bar{x})$ \emph{fits} a finite set of weighted data examples $\dE$ if it fits every  example in $\dE$. Negative, positive, exact positive and lower-bound positive weighted examples are defined as expected.  We denote by $\cqfit_{bb}$ the problem of, given finite sets $\dE^+$ and $\dE^-$ of weighted positive and negative examples, decide whether there is a CQ fitting $\dE^+$ and $\dE^-$.\footnote{Weighted structures are encoded by listing its domain elements and,
for each relation, the tuples in its support together with their weights in binary.
Thus, our upper bounds also apply when weights are encoded in unary.}

As $\cqfit_{bs}$ is a special case of $\cqfit_{bb}$, all lower bounds
from Section~\ref{sec:bag-set-lower} carry over immediately. In particular,
$\cqfit_{bb}$ is $\coNEXP$-hard when target multiplicities are encoded
in unary and $\coNtwoEXP$-hard when they are encoded in binary.
Moreover, a smallest fitting CQ can be exponentially large in the unary
case and doubly exponentially large in the binary case. All these lower
bounds hold even for Boolean CQs with only exact positive examples.

We obtain matching upper bounds for $\cqfit_{bb}$ via a reduction to  $\cqfit_{bs}$. 

\begin{restatable}{theorem}{theobagbag}
\label{theo:upper-bound-bagbag}
$\cqfit_{bb}$ is in $\coNEXP$ when target counts are encoded in unary, and in $\coNtwoEXP$ when they are encoded in binary.
\end{restatable}

\begin{proof}[Proof sketch]
For each example with target count $k$, replacing every tuple weight
greater than $k+1$ by $k+1$ preserves fitting. We  translate weighted
structures into relational structures by replacing each tuple $R(\bar a)$
of positive weight $w$ with $w$ tuples
$\widetilde{R}(\bar a,c_1),\dots,\widetilde{R}(\bar a,c_w)$,
where $c_1,\dots,c_w$ are fresh for each tuple. This reduces 
$\cqfit_{bb}$ to  $\cqfit_{bs}$, with all counts in the resulting instance
written in unary. The translation takes polynomial
time for unary input counts and at most exponential time for binary ones.
Both claims follow from the unary case of Corollary~\ref{coro:upper-bound-fitting-bs}.
\end{proof}



The proof of Theorem~\ref{theo:upper-bound-bagbag} also yields matching
upper bounds on the size of a smallest fitting
CQ for $\cqfit_{bb}$. See Appendix~\ref{app:bag-bag} for details.

\section{Unions of Conjunctive Queries}
\label{sec:ucqs}

We now extend our results to unions of conjunctive queries. A \emph{union of conjunctive queries} (UCQ) $Q$ over a relational signature $\sigma$ is an expression of the form
\[
Q=q_1(\bar x_1)\vee\cdots\vee q_\ell(\bar x_\ell),
\]
where $\ell\geq 1$ and each $q_j(\bar x_j)$ is a CQ over $\sigma$ such that all tuples $\bar x_j$ have the same arity $m\geq 0$.
Given a relational structure $\B$ over $\sigma$, the \emph{evaluation of $Q$ over $\B$ under bag-set semantics} is the function $Q^{\B}: B^m\to\mathbb{Z}_{\geq 0}$ defined by
\[
Q^{\B}(\bar b)=\sum_{j=1}^{\ell} q_j^{\B}(\bar b), 
\qquad\text{for every $\bar b\in B^m$}.
\]
The same CQ may occur multiple times in $Q$, contributing once to the sum for each occurrence. The \emph{evaluation of $Q$ under
bag-bag semantics} is defined analogously over weighted structures.

The notion of fitting a set of data examples extends naturally to UCQs. In this case, we denote by $\ucqfit_{bs}$ and $\ucqfit_{bb}$ the
corresponding fitting problems under bag-set and bag-bag semantics, respectively. Interestingly, allowing unions preserves the complexity of fitting under both semantics, in sharp contrast with set semantics, where the complexity drops from $\coNEXP$-complete to $\coNP$-complete~\cite{BarceloR17,tenCateDFL23}.

\begin{theorem}
\label{theo:ucq-fitting}
Both $\ucqfit_{bs}$ and $\ucqfit_{bb}$ are $\coNEXP$-complete when
target multiplicities are encoded in unary and $\coNtwoEXP$-complete
when they are encoded in binary. The lower bounds hold even for Boolean UCQs with two exact positive examples and no negative
examples.
\end{theorem}

We present the argument for bag-set semantics. The same argument applies to bag-bag semantics.

\paragraph{\bf Lower bounds.}

The key observation is that we can force a fitting UCQ to consist
of a single disjunct. Recall the one-element full structure
$\FullSingleton$ from Section~\ref{sec:prelims}. Since every
Boolean CQ admits exactly one homomorphism to $\FullSingleton$,
we have $Q^{\FullSingleton}=\ell$ for every Boolean UCQ $Q$
with $\ell$ disjuncts. Thus, adding the exact positive example
$(\FullSingleton,=,1)$ to an instance of $\bcqfit_{bs}^{=}$
ensures that every fitting UCQ consists of a single CQ.
The lower bounds now follow immediately from the hardness results for single exact positive examples in Section~\ref{sec:bag-set-lower}.

\paragraph{\bf Upper bounds.}

The idea is to distribute the prescribed multiplicities among
the disjuncts of a potential fitting UCQ and solve a separate
instance of $\cqfit_{bs}$ for each disjunct.

Let $(\dE^+,\dE^-)$ be an instance of $\ucqfit_{bs}$, where $\dE^+=\{(\B_i,\bar b_i,\star_i,k_i)\mid i\in[n]\}$
and let $K=\sum_{i=1}^n k_i$. We assume that $n>0$, since in
the absence of positive examples, a fitting UCQ exists if and
only if a fitting CQ exists.

Observe first that whenever there is a fitting UCQ, there is
one with at most $K$ disjuncts. Indeed, for each positive
example $i\in[n]$, we can retain at most $k_i$ disjuncts whose
combined contribution to the multiplicity of $\bar b_i$ over
$\B_i$ is at least $k_i$. Keeping only the disjuncts selected
for at least one positive example yields a fitting UCQ with
at most $K$ disjuncts.

For each $\ell\in[K]$, consider a matrix
$M=(m_{ij})\in\mathbb{Z}_{\geq 0}^{n\times\ell}$ satisfying
\[
\sum_{j=1}^{\ell}m_{ij}=k_i
\qquad\text{for every }i\in[n].
\]
We call such a matrix \emph{admissible}. Intuitively, $m_{ij}$
specifies the contribution required from the $j$-th disjunct
to the multiplicity prescribed by the $i$-th positive example.

For each column $j\in[\ell]$, let $I_j^M$ be the instance of
$\cqfit_{bs}$ obtained from $(\dE^+,\dE^-)$ by replacing each
positive example $(\B_i,\bar b_i,\star_i,k_i)$ with
$(\B_i,\bar b_i,\star_i,m_{ij})$, while leaving all negative
examples unchanged. When $m_{ij}=0$, the resulting example is
negative if $\star_i$ is $=$ and can be omitted if $\star_i$
is $\geq$.

\begin{proposition}
\label{prop:ucq-distribution}
There exists a UCQ fitting $(\dE^+,\dE^-)$ if and only if
there exist $\ell\in[K]$ and an admissible matrix $M$ with
$\ell$ columns such that $I_j^M$ admits a fitting CQ for
every $j\in[\ell]$.
\end{proposition}

\begin{proof}
By the observation above, we may take a fitting UCQ with
$\ell\in [K]$ disjuncts. Initially, set $m_{ij}$ to the contribution
of the $j$-th disjunct to the $i$-th positive example. For an exact
positive example, the entries in row $i$ already sum to $k_i$.
For a lower-bound positive example, we may decrease some entries
until their sum is exactly $k_i$. This yields an admissible matrix
$M$ such that each disjunct $q_j$ fits $I_j^M$.  Conversely, let $q_j$ fit $I_j^M$ for each $j$. 
By additivity, their union has multiplicity $\sum_j m_{ij}=k_i$ on each exact
positive example and at least $k_i$ on each lower-bound example.
It has multiplicity zero on every negative example.
\end{proof}

By Proposition~\ref{prop:ucq-distribution}, to certify that no
fitting UCQ exists, we deterministically enumerate all admissible
matrices $M$ with at most $K$ columns. For each such matrix,
we guess a column $j$ and certify that $I_j^M$ admits no fitting
CQ. There are at most $\sum_{\ell=1}^{K}(K+1)^{n\ell}\leq K(K+1)^{nK}$ matrices to consider, and
each instance $I_j^M$ has polynomial size in the original input.
Thus, by Corollary~\ref{coro:upper-bound-fitting-bs}, the entire
certificate can be guessed and verified in exponential time
for unary multiplicities and doubly exponential time for binary
multiplicities. This establishes the desired upper bounds.

\section{Final Remarks}\label{sec:final}

We have initiated a systematic study of the fitting problem under bag semantics. For CQs, we showed that the problem is $\coNEXP$-complete when output multiplicities are encoded in unary and $\coNtwoEXP$-complete when they are encoded in binary, and that the size of a smallest fitting CQ is, in the worst case, exponential and doubly exponential, respectively. These results hold under both bag-set and bag-bag semantics. The complexity bounds also extend to UCQs, in contrast with set semantics, where moving from CQs to UCQs makes fitting considerably easier. At the core of our analysis lies the homomorphism-count realizability problem, for which we showed that realizations can always be found as induced substructures of direct products, and that the search for such a substructure can be replaced by purely universal checks. We believe that this problem, a natural counterpart of homomorphism reconstructibility~\cite{BokerHRSS26,GervensGHS26}, is of independent interest.


Our work opens up several directions for future research.
\begin{itemize}
\item Our lower bounds use relations of arity three, and we do not know whether they hold over binary signatures, in particular for $\homcountreal$ on graphs. 
\item It would be interesting to identify restrictions under which fitting becomes easier, for instance by bounding the number of examples or the output multiplicities, or by requiring the fitting query to be acyclic or of bounded treewidth, as in~\cite{BarceloR17,tenCateDFL23}.
\item We considered both exact and lower-bound positive examples. A natural extension is to allow \emph{upper-bound positive examples} as well. Another closely related problem is \emph{definability}, where the entire output bag of a query is prescribed over a single structure. We believe that our techniques can be extended to both settings.
\item Extremal fitting queries, such as most-specific and
most-general ones, have been studied under set semantics
in~\cite{tenCateDFL23}. It would be interesting to investigate
the existence and computation of extremal fitting queries under bag semantics.
\item Bag semantics corresponds to annotations over the counting semiring. It remains to be seen to what extent our techniques extend to fitting over other semirings~\cite{DeutchG19} or to more expressive query languages, such as CQs with inequalities or negation.
\end{itemize}


 \bibliographystyle{elsarticle-num}
\bibliography{biblio}

\appendix
\section{Omitted Proofs from Section~\ref{sec:prelims}}

\subsection{Proof of Proposition~\ref{prop:red-cq-fit-bs}}
\label{app:prop-red-cq-fit-bs}

Recall the statement of Proposition~\ref{prop:red-cq-fit-bs}:

\propfit*

We first present a polynomial-time reduction $\Phi_1$ from $\cqfit_{bs}$ to $\bcqfit_{bs}$. 

\medskip

Let $(\dE^+,\dE^-)$ be an instance of $\cqfit_{bs}$ over a signature
$\sigma$, and let $m$ be the common arity of its examples. If $m=0$, we are done, so
assume $m>0$. 
The idea is to use a fresh unary relation $P_j$ to record the $j$-th coordinate of each example tuple.

Let $\tau=\sigma\cup\{P_1,\ldots,P_m\}$. For each input example
$(\B,\bar b,\star,k)$, where $\bar b=(b_1,\ldots,b_m)$, let
$\B_{\bar b}$ be the expansion of $\B$ to $\tau$ in which
$P_j^{\B_{\bar b}}=\{b_j\}$ for every $j\in[m]$. Replace the input
example by the Boolean example $(\B_{\bar b},\star,k)$. The reduction also outputs
the following examples:
\begin{itemize}
\item An exact positive example $(\U,=,1)$, where $\U$ has domain
$\{0,1\}$, $R^{\U}=\{(0,\ldots,0)\}$ for every $R\in\sigma$, and
$P_j^{\U}=\{0,1\}$ for every $j\in[m]$.
\item For each $j\in[m]$, a negative example $(\N_j,=,0)$,
where $\N_j$ has domain $\{0\}$, $R^{\N_j}=\{(0,\ldots,0)\}$ for every $R\in\sigma$, and for every $\ell\in [m]$
$$P_\ell^{\N_j} = 
\begin{cases}
\emptyset & \ell=j\\
\{0\} & \ell\neq j.
\end{cases}$$
\end{itemize}

\medskip

For correctness, suppose first that $q(\bar x)$ fits the input
instance, where $\bar x=(x_1,\ldots,x_m)$. Let $q'$ be the Boolean
CQ obtained by adding the atoms $P_1(x_1),\ldots,P_m(x_m)$ to $q$. For every input example $(\B,\bar b,\star,k)$, these
atoms require precisely that $x_j$ map to $b_j$ for every $j\in[m]$.
Hence, $\nhom(\A_{q'},\B_{\bar b})=\nhom(\A_q,\B,\bar x,\bar b)$, and thus $q'$ fits each example $(\B_{\bar b},\star,k)$. 
It also fits $(\U,=,1)$, since every variable of $q'$ occurs in a $\sigma$-atom
and then the constant-zero map is the unique homomorphism to $\U$. Finally, $q'$ fits each
$(\mathbf{N}_j,=,0)$ because it contains the atom $P_j(x_j)$.

Conversely, suppose that a Boolean CQ $q'$ fits the output instance $\Phi_1(\dE^+,\dE^-)$.
For every $j\in[m]$, the query $q'$ contains at least one $P_j$-atom,
since otherwise the constant map to $0$ would be a homomorphism to
$\mathbf{N}_j$. Moreover, every variable of $q'$ occurs in a
$\sigma$-atom. Indeed, if a variable occurred only in atoms over
$P_1,\ldots,P_m$, then both the constant map to $0$ and the map
sending just that variable to $1$ would be homomorphisms to $\U$,
contradicting $\nhom(\A_{q'},\U)=1$.

Define a CQ $q(\bar x)$ from $q'$ as follows. For each $j\in[m]$, identify all variables of $q'$ occurring in $P_j$-atoms,
and let $x_j$ denote their common variable after all identifications
have been made. Remove the $P_j$-atoms and take $\bar{x} = (x_1,\ldots,x_m)$
as the tuple of free variables of $q$. Every $x_j$ still occurs in
a $\sigma$-atom, so $q$ is a well-defined CQ. For each input example $(\B, \bar b,\star,k)$,
every homomorphism from $\A_{q'}$ to $\B_{\bar b}$ sends all variables
occurring in $P_j$-atoms to $b_j$. It therefore induces a homomorphism
from $\A_q$ to $\B$ sending $\bar x$ to $\bar b$. Conversely, every
such homomorphism lifts uniquely to $\A_{q'}$ by assigning each
original variable the value of its representative. It follows that $\nhom(\A_q,\B,\bar x,\bar b)=\nhom(\A_{q'},\B_{\bar b})$, and 
then  $q$ fits every input example.

\medskip

Now we present a polynomial-time reduction $\Phi_2$ from $\bcqfit_{bs}$ to $\bcqfit_{bs}^=$.

\medskip

Let $(\dE^+,\dE^-)$ be an instance of $\bcqfit_{bs}$.  Let $\sigma$ be the common signature of all the examples in $(\dE^+,\dE^-)$. Let $\{(\B_i,\geq, k_i)\mid   i\in [p]\}$, where $p > 0$, be the  lower-bound positive examples in $\dE^+$. We assume that the domains $B_i$ are pairwise disjoint. Define $\mathcal{B} = \bigcup_{i=1}^{p} B_i$.
The reduction produces examples over the signature
$$ \tau=\sigma \cup \{P\}\cup \{T_b \mid b\in \mathcal{B}\},  $$
where $ar(P)=2$ and $ar(T_b)=3$, for every $b\in \mathcal{B}$.


The idea is to replace each lower-bound positive example
$(\B_i,\geq,k_i)$ by an exact positive example $(\C_i,=,k_i)$ over
the extended signature $\tau$. The structure $\C_i$ agrees with
$\B_i$ on every relation in $\sigma$. Suppose that a Boolean CQ $q$
fits $(\B_i,\geq,k_i)$. For each $i\in[p]$, we select exactly $k_i$
homomorphisms from $\A_q$ to $\B_i$. Using the auxiliary relations
$P$ and $T_b$, we add atoms to $q$ to obtain a single Boolean CQ $q'$
with the following property for every $i\in[p]$. Each selected
homomorphism extends uniquely to a homomorphism from $\A_{q'}$ to
$\C_i$, and each unselected homomorphism has no such extension.
Thus $q'$ has exactly $k_i$ homomorphisms to $\C_i$. For the converse,
we add two global examples. They ensure that, for any Boolean CQ $q'$
fitting the output instance $\Phi_2(\dE^+,\dE^-)$, its $\sigma$-atoms form a Boolean CQ $q$
and distinct homomorphisms from $\A_{q'}$ to $\C_i$ have distinct
restrictions to $\A_q$. These restrictions give at least $k_i$
homomorphisms from $\A_q$ to $\B_i$, as required.

\medskip

The reduction $\Phi_2$ outputs an instance $(\mathcal{F}^+, \mathcal{F}^-)$ of $\bcqfit_{bs}^{=}$ defined as follows:
\begin{enumerate}
\item For each exact positive example $(\B, =,k)\in \dE^+$, add the example $(\widetilde{\B}, =, k)$ to $\mathcal {F}^+$, where $\widetilde{\B}$ is the relational structure over $\tau$ with  domain $B\cup \{\star\}$, where $\star$ is a fresh element not in $B$, and relations:
\begin{align*}
& R^{\widetilde{\B}} = R^{\B} \qquad \text{for each $R\in \sigma$,} \\
& P^{\widetilde{\B}} = \{(\star,\star)\}, \\
& T_b^{\widetilde{\B}} = \{(\star,b',\star)\mid b'\in B\} \qquad \text{for each $b \in \mathcal{B}$.} 
\end{align*}
\item For each negative example $(\B, =,0)\in \dE^-$, add the example $(\widetilde{\B}, =, 0)$ to $\mathcal {F}^-$, where $\widetilde{\B}$ is defined exactly as in (1).
\item For each lower-bound example $(\B_i,\geq, k_i)$, with $i\in [p]$, add the example $(\C_i,=, k_i)$, where $\C_i$ is the relational structure over $\tau$ with  domain $B_i\cup \{0,1\}$, where $0,1$ are fresh elements not in $B_i$, and relations:
\begin{align*}
& R^{\C_i} = R^{\B_i}  \qquad \text{for each $R\in \sigma$,} \\
& P^{\C_i}=\{(0,1)\}, \\
& T_b^{\C_i} = \{(s,b',t) \mid s,t\in\{0,1\},\, b'\in B_i,\,  t = f_b(s,b')\} \qquad \text{for each $b \in \mathcal{B}$,} 
\end{align*}
where, for every $s\in\{0,1\}$ and $b'\in B_i$, the function $f_b$ is defined as:
\begin{align*}
f_b(s,b') = 
\begin{cases}
1 & s=1 \\
0 & \text{$s=0$ and $b'=b$}\\ 
1 & \text{$s=0$ and $b'\neq b$.}
\end{cases}
\end{align*}
The relation $T_b$ compares the element $b'$ in its second
coordinate with $b$. If they agree, it copies the input bit $s$ to
the third coordinate. If they differ, it outputs $1$. Thus, along a sequence of such comparisons starting from
$0$, the bit ends at $1$ exactly when an element mismatch has occurred.
\item Finally, let $\U$ and $\overline{\U}$ be the relational structures over $\tau$ with domains $\{0,1\}$ and $ \{0\}$, respectively, and relations:
\begin{align*}
& R^{\U} = \{(0,\dots,0)\}  && R^{\overline{\U}} = \emptyset && \text{for each $R\in \sigma$, } \\
& P^{\U} = \{(0,0)\} && P^{\overline{\U}} = \{(0,0)\}, \\
& T_b^{\U} = \{0,1\}^3\setminus\{(0,0,1)\} && T_b^{\overline{\U}} = \{(0,0,0)\} &&  \text{for each $b \in \mathcal{B}$.}
\end{align*}
We add the exact positive example $(\U, =, 1)$ to $\mathcal{F}^+$ and the negative example $(\overline{\U}, =, 0)$ to $\mathcal{F}^-$.
\end{enumerate}

\medskip





For the correctness of the reduction, suppose first that there is a Boolean CQ $q$ over $\sigma$ that fits $(\dE^+,\dE^-)$. Let $Y=\{y_1,\dots,y_n\}$ be the set of variables of $q$. Since $q$ fits each lower-bound positive example $(\B_\ell,\geq,k_\ell)$, we may choose, for
each $\ell\in [p]$, a set $H_\ell\subseteq\sethom(\A_q,\B_\ell)$ of exactly
$k_\ell$ homomorphisms. For each $\ell\in [p]$ and each homomorphism $h\in \sethom(\A_q,\B_\ell)\setminus H_i$, define the Boolean CQ $\theta_{\ell,h}$ as
$$\theta_{\ell,h} = P(z_0,z_n) \, \wedge\, \bigwedge_{j=1}^n T_{h(y_j)}(z_{j-1},y_j,z_j). $$
We choose the variables $z_0,\dots,z_n$ fresh for each pair $(\ell,h)$,
so that distinct CQs $\theta_{\ell,h}$ share only the variables in
$Y$. We then define the Boolean CQ $q'$ over $\tau$ by
$$ q' = q \,\wedge\, \bigwedge_{\ell\in[p]} \bigwedge_{h\in\sethom(\A_q,\B_\ell)\setminus H_\ell} \theta_{\ell,h}. $$
We claim that $q'$ fits $(\mathcal{F}^+,\mathcal{F}^-)$. As $q$ has at least one atom, $q'$ fits $(\overline{\U}, =, 0)$. Let $g$ be a homomorphism from $\A_{q'}$ to $\U$. Then $g$ must map the variables in $Y$ to $0$, as each variable in $Y$ appears  in a relation $R\in \sigma$, and $R^{\U}=\{(0,\dots,0)\}$. For each $\theta_{\ell,h}$, we have that $g(z_0)=0$, as $P^{\U}=\{(0,0)\}$. Since $(0,0,1)\not\in T_b^{\U}$, for every $b\in\mathcal{B}$, it follows that $g(z_j)=0$, for every $j\in [n]$. We obtain that $g$ must be the constant map $0$ and then $q'$ fits $(\U, =, 1)$.

Let $(\B,=,k)$ be an exact positive example of $\dE^+$. Every homomorphism from $\A_{q'}$ to $\widetilde{\B}$ is an extension of a homomorphism from $\A_q$ to $\B$. On the other hand, each homomorphism from $\A_q$ to $\B$ has a unique extension to a homomorphism from $\A_{q'}$ to $\widetilde{\B}$: all the fresh variables $z_0,\dots,z_n$ are mapped to $\star$.  It follows that $\nhom(\A_{q'},\widetilde{\B}) = \nhom(\A_q,\B) = k$. Hence $q'$ fits $(\widetilde{\B},=,k)$. The same argument implies that $q'$ fits $(\widetilde{\B},=,0)$, for every negative example $(\B,=,0)$ in $\dE^-$.

Let $(\B_i,\geq,k_i)$ be a lower-bound positive example of $\dE^+$, where $i\in [p]$. Every homomorphism from $\A_{q'}$ to $\C_i$ is an extension of a homomorphism from $\A_q$ to $\B_i$. We show that every homomorphism in $H_i\subseteq \sethom(\A_q,\B_i)$ has a unique extension in $\sethom(\A_{q'},\C_i)$ and every homomorphism in $\sethom(\A_q,\B_i)\setminus H_i$ has no extension in $\sethom(\A_{q'},\C_i)$. As $|H_i|=k_i$, we obtain that $\nhom(\A_{q'},\C_i)=k_i$ and then $q'$ fits $(\C_i,=,k_i)$. Overall, we conclude that $q'$  fits $(\mathcal{F}^+,\mathcal{F}^-)$.  

Take $g:\{y_1,\dots,y_n\}\to B_i$ in $H_i$. It suffices to show that, for each  conjunct $\theta_{\ell,h}$ of $q'$, $g$ can be uniquely extended to a homomorphism to $\C_i$. Take such a conjunct $\theta_{\ell,h}$, where $\ell\in[p]$ and $h\in\sethom(\A_q,\B_\ell)\setminus H_\ell$.  It must be the case that $g\neq h$. Indeed, if $\ell=i$, then $h\in\sethom(\A_q,\B_i)\setminus H_i$ and $g\in H_i$; otherwise $g\neq h$ as $B_i\cap B_\ell=\emptyset$. 
Let $m_{\ell, h}$ be the smallest $j\in [n]$ such that $g(y_j)\neq h(y_j)$. Then $\theta_{\ell,h}$ can be written as
$$\theta_{\ell,h} =  P(z_0,z_n) \, \wedge\, \underbrace{\bigwedge_{j=1}^{m_{\ell, h}-1} T_{h(y_j)}(z_{j-1},y_j,z_j)}_{\theta_0} \, \wedge\, \underbrace{\bigwedge_{j=m_{\ell, h}}^{n} T_{h(y_j)}(z_{j-1},y_j,z_j)}_{\theta_1}.$$
Since $P^{\C_i}=\{(0,1)\}$, any extension $g'$ of $g$ satisfying
$\theta_{\ell,h}$ must map $z_0$ to $0$ and $z_n$ to $1$. In every atom
of $\theta_0$, the compared elements agree, so the value $0$ is copied
from $z_0$ through $z_{m_{\ell,h}-1}$. In the first atom of $\theta_1$,
the compared elements differ, so $g'(z_{m_{\ell,h}})=1$. This value is
then copied through all remaining atoms of $\theta_1$. Thus, assigning
$0$ to $z_0,\ldots,z_{m_{\ell,h}-1}$ and $1$ to
$z_{m_{\ell,h}},\ldots,z_n$ satisfies every atom of $\theta_{\ell,h}$,
and each of these assignments is forced. Hence $g$ has a unique
extension in $\sethom(\A_{\theta_{\ell,h}},\C_i)$.

Take now $g\in \sethom(\A_q,\B_i)\setminus H_i$. By construction,
$\theta_{i,g}$ is a conjunct of $q'$. Suppose that $g$ has an extension
$g'\in\sethom(\A_{q'},\C_i)$. The atom $P(z_0,z_n)$ of $\theta_{i,g}$
forces $g'(z_0)=0$ and $g'(z_n)=1$. However, since $g'(y_j)=g(y_j)$
for every $j\in[n]$, each atom $T_{g(y_j)}(z_{j-1},y_j,z_j)$ copies
the value of $z_{j-1}$ to $z_j$. It follows that $g'(z_n)=g'(z_0)=0$;
a contradiction. Hence $g$ has no extension in $\sethom(\A_{q'},\C_i)$.

\medskip

For the converse, suppose that there is a Boolean CQ $q'$  over $\tau$ that fits $(\mathcal{F}^+,\mathcal{F}^-)$. Write $q'=q\wedge \theta$ where $q$ contains the atoms over relations in $\sigma$ and $\theta$ contains the atoms over relations in $\tau\setminus\sigma$. Since $q'$ fits $(\overline{\U},=,0)$, $q$ contains at least one atom and hence is a well-defined CQ over $\sigma$. We show that $q$ fits $(\dE^+,\dE^-)$. We start by proving that $q'$ has a particular shape. 

Let $Y$ be the set of variables of $q$. Let $Y_{\text{det}}$ be the smallest set of variables of $q'$ that
contains all variables in $Y$ and all variables occurring in $P$-atoms
of $\theta$, and satisfies the following condition: whenever
$T_b(x,y,z)$ is an atom of $\theta$ and $x,y\in Y_{\text{det}}$, we
have $z\in Y_{\text{det}}$. We claim that $Y_{\text{det}}$ must contain all variables of $q'$. By contradiction, 
suppose the set $\overline{Y}_{\text{det}}$ of variables of $q'$ outside $Y_{\text{det}}$ is nonempty. 
Consider the map $h$ that sends each variable in $Y_{\text{det}}$ to $0$ and each variable of $\overline{Y}_{\text{det}}$ to $1$. 
This is a homomorphism from $\A_{q'}$ to $\U$: all $\sigma$-atoms and $P$-atoms are mapped to all-zero tuples and no atom $T_b(x,y,z)$ can be mapped to $(0,0,1)$, since $x,y\in Y_{\text{det}}$ implies $z\in Y_{\text{det}}$. The constant-zero map is also a homomorphism from $\A_{q'}$ to $\U$. Since $\overline{Y}_{\text{det}}$ is nonempty, these two homomorphisms are distinct, contradicting the fact that $q'$ fits $(\U,=,1)$.

Let $Z$ be the set of variables of $q'$ that occur in some $P$-atom or in the first or third coordinate of some $T_b$-atom. We claim that (i) $Z$ and $Y$ are disjoint and (ii) every variable occurring in the second coordinate of a $T_b$-atom of $q'$ belongs to $Y$. Since $q'$ fits $(\C_1,=,k_1)$ and  $k_1>0$, there is a homomorphism $h\in\sethom(\A_{q'}, \C_1)$. To see (i), suppose that $y\in Z\cap Y$.  Then we would have both $h(y)\in \{0,1\}$ and $h(y)\in B_1$; a contradiction. For (ii), suppose, for a contradiction, that a variable $y\notin Y$ occurs in the second coordinate of a $T_b$-atom. Then $h(y)\in B_1$, so $y\notin Z$, since otherwise we would also have $h(y)\in\{0,1\}$. Thus $y$ lies outside $Y$ and occurs neither in a $P$-atom nor in the third coordinate of a $T_b$-atom. By the definition of $Y_{\text{det}}$, this implies that $y\notin Y_{\text{det}}$, contradicting the fact that $Y_{\text{det}}$ contains every variable of $q'$.

Now we prove that $q$ fits $(\dE^+,\dE^-)$. Take an exact positive
example $(\B,=,k)$ in $\dE^+$. As $\B$ and $\widetilde{\B}$ agree on $\sigma$, 
every homomorphism in $\sethom(\A_{q'},\widetilde{\B})$ is an extension of a homomorphism in $\sethom(\A_{q},\B)$. 
By conditions (i) and (ii) above, $Y$ and $Z$ partition
the variables of $q'$, and every $T_b$-atom has its middle variable in
$Y$ and its other two variables in $Z$. Thus, each homomorphism
$g\in\sethom(\A_q,\B)$ extends to a homomorphism from $\A_{q'}$ to
$\widetilde{\B}$ by mapping every variable in $Z$ to $\star$. This
extension is unique, since the relations of $\widetilde{\B}$
force every variable in $Z$ to take the value $\star$. It follows that
$\nhom(\A_q,\B)=\nhom(\A_{q'},\widetilde{\B})=k$, so $q$ fits
$(\B,=,k)$. The same argument  shows that $q$ fits every
negative example in $\dE^-$.

Let $(\B_i,\geq,k_i)$ be a lower-bound positive example in $\dE^+$,
where $i\in [p]$. Again, every homomorphism in $\sethom(\A_{q'},\C_i)$ is an extension of a homomorphism in $\sethom(\A_{q},\B_i)$. 
We show that two different homomorphisms in $\sethom(\A_{q'},\C_i)$ must have different restrictions on $Y$.
By contradiction, suppose $g_1\neq g_2\in\sethom(\A_{q'},\C_i)$ agree on $Y$. 
They also agree on every variable occurring in a $P$-atom, since $P^{\C_i}=\{(0,1)\}$.
Moreover, for every atom $T_b(x,y,z)$ of $\theta$, agreement on $x$
and $y$ implies agreement on $z$, since its value is determined by the function
$f_b$. Thus the set of variables on which $g_1$ and $g_2$ agree
contains $Y$ and all variables occurring in $P$-atoms, and is closed
under the rule defining $Y_{\text{det}}$. It therefore contains
$Y_{\text{det}}$, which is the entire set of variables of $q'$. Hence
$g_1=g_2$, a contradiction. Since $q'$ fits $(\C_i,=,k_i)$, we
obtain $\nhom(\A_q,\B_i)\geq\nhom(\A_{q'},\C_i)=k_i$. Thus $q$ fits
every lower-bound positive example and hence fits $(\dE^+,\dE^-)$.

\medskip

The final required reduction $\Phi$ is the composition of $\Phi_1$ and $\Phi_2$.
The size bound follows by simple inspection of the previous correctness proofs. Indeed, 
in the reduction $\Phi_2$, suppose that there is a Boolean CQ $q'$ that fits $\Phi_2(\dE^+,\dE^-)$. 
The converse of the correctness proof for $\Phi_2$ shows that there is a Boolean CQ $q$ that fits $(\dE^+,\dE^-)$, 
where $q$ is obtained from $q'$ by removing atoms. Hence, the size of $q$ is bounded by the size of $q'$. 
On the other hand,  suppose that there is a Boolean CQ $q'$ that fits $\Phi_1(\dE^+,\dE^-)$. 
The converse of the correctness proof for $\Phi_1$ shows that there is a CQ $q(\bar x)$ that fits $(\dE^+,\dE^-)$, 
where $q$ is obtained from $q'$ by removing atoms and identifying variables.
In particular, the size of $q$ is bounded by the size of $q'$.

\subsection{Proof of Proposition~\ref{prop:equiv-hom-count-fitting}}
\label{app:prop-equiv-hom-count-fitting}

Here we show Proposition~\ref{prop:equiv-hom-count-fitting}. 
For convenience, we recall the statement of the proposition:

\propcount*

We start with (1). Let $(\dE^+,\dE^-)$ be an instance of $\bcqfit_{bs}^{=}$. 
The reduction $\Phi$ outputs the following instance of $\homcountreal$:

\begin{itemize}
    \item For each $(\B,=,k)$ exact positive example, add $(\B,k)$ to the instance. 
    \item For each $(\B,=,0)$ negative example, add $(\B,0)$ to the instance.
    \item Additionally, add $(\C,1)$ to the instance, where $\C$ has domain $\{0,1\}$ and relations
    \[
    R^{\C} = \{(0,\dots,0)\}
    \]
    for every $R \in \sigma$, where $\sigma$ is the signature of $(\dE^+,\dE^-)$.
\end{itemize}

Note that any structure $\A$, $\nhom(\A,\C)=1$ iff $\A$ has no isolated elements. Indeed, 
if $\A$ has no isolated elements, every element participates in a relation tuple, and hence, there is a unique homomorphism to $\C$, namely, the $0$-constant map. Conversely, if $\A$ has an isolated element $a$, then we have at least two homomorphisms to $\C$: 
the $0$-constant map and the map that assigns $1$ to $a$ and $0$ to the remaining elements of $\A$.

Let us see that the reduction is correct. If there is a Boolean CQ $q$ that fits $(\dE^+,\dE^-)$, then $\A_q$, the canonical structure of $q$, realizes $\Phi(\dE^+,\dE^-)$, since $\A_q$ has no isolated elements and then  $\nhom(\A_q,\C)=1$. Conversely, if $\A$ realizes $\Phi(\dE^+,\dE^-)$, then it has no isolated elements. The Boolean CQ $q$ with $\A_q=\A$ is well-defined and it fits $(\dE^+,\dE^-)$. In this case, the size of $q$ is bounded by (and in fact equal to) the size of $\A$.

\medskip

Let us move to item (2). Take an instance $I=(\B_1,\dots,\B_n,k_1,\dots,k_n)$ of $\homcountreal$. The reduction $\Psi$ outputs the following instance of $\bcqfit_{bs}^{=}$. Define the signature $\sigma'=\sigma\cup U$, where $\sigma$ is the signature of the structures $\B_1,\dots,\B_n$ and $U$ is a fresh unary relation symbol. For each $\B_i$, define $\B_i'$ as the structure over $\sigma'$ with domain $B_i$ and relations:
\[
R^{\B_i'} = R^{\B_i} \qquad\text{for every $R\in \sigma$} \qquad \text{and} \qquad U^{\B'_i} = B_i.
\]
The reduction outputs the set of data examples $\Psi(I)=\{(\B'_i,=,k_i)\mid i\in [n]\}$.

Suppose that there is a structure $\A$ over $\sigma$ that realizes $I$. Take the structure $\A'$ over $\sigma'$ that extends $\A$ with $U^{\A'}=A$. As every element of $\B'_i$ is part of the relation $U$, we have $\nhom(\A,\B_i) = \nhom(\A',\B'_i)$. Then, the Boolean CQ $q$ such that $\A_q=\A'$ is well-defined, as $\A'$ has no isolated elements, and it fits  $\Psi(I)$. Now suppose that there is a Boolean CQ $q$ that fits $\Psi(I)$. Take $\A$ to be the structure over $\sigma$ resulting from $\A_q$, which is defined over $\sigma'$, by ignoring the relation $U$. It follows that $\A$ realizes $I$. Moreover, the size of $\A$ is bounded by the size of $q$. Note also that the number of examples and the counts of  $\Psi(I)$ are the same as in $I$.

\section{Additional Details for Section~\ref{sec:bag-set-upper}}

\subsection{Proof of Proposition~\ref{prop:elimination-one-structure-k1}}
\label{app:elimination-one-structure-k1}

Recall the statement of the proposition:

\propkone*

Suppose first that $(\B,1)$ is realizable. By Proposition~\ref{prop:char-real-products}, there is a good set $X\subseteq B$, that is, a nonempty subset $X$ such that the only homomorphism from $\B[X]$ to $\B$ is the identity mapping. Towards a contradiction, 
suppose that $\B$ admits an elimination order $g_1,\dots,g_m$, for $m\geq 1$. 
For each $i\in[m+1]$, define $Z_i$ as in the definition of an elimination order. 
Take a minimal $i\in [m]$ such that $X\subseteq Z_i$ but $X\not\subseteq Z_{i+1}$. It follows that $g_i\in \sethom(\B[Z_i],\B)$ and $Z_{i+1} = \{b\in Z_i\mid g_i(b)=b\}$. Since $X\not\subseteq Z_{i+1}$, there is $x\in X$ such that $g_i(x)\neq x$. As $g_i$ is also a homomorphism from $\B[X]$ to $\B$, this is a contradiction.

Assume now that $(\B,1)$ is not realizable.  By Proposition~\ref{prop:char-real-products}, there are no good subsets of $B$. We can define an elimination order for $\B$ iteratively. Starting with  $Z_1=B$, take $i\geq 1$. The set $Z_i$ cannot be good. Hence, there is a homomorphism $g_i\in \sethom(\B[Z_i],\B)$ such that $\{b\in Z_i\mid g_i(b)\neq b\}\neq \emptyset$. Define $Z_{i+1}:=\{b\in Z_i\mid g_i(b)=b\}$. It holds that $Z_{i+1}\subsetneq Z_i$ as required. In particular, there is $m\geq 1$ such that $Z_{m+1}=\emptyset$. Thus, $g_1,\dots, g_m$ is an elimination order for $\B$.

\subsection{Proof of Proposition~\ref{prop:elimination-one-structure-kgeq2}}
\label{app:elimination-one-structure-kgeq2}

Recall the statement of the proposition:

\propkgeqtwo*

Suppose first that there is a good subset $X\subseteq B^k$ such that $S\subseteq X$. Towards a contradiction, 
suppose that there is an $S$-elimination order $g_1,\dots,g_m$, for $m\geq 1$. 
For each $i\in[m]$, define $Z_i$ as in the definition of an $S$-elimination order. 
We have two cases:
\begin{itemize}
\item There is $i\in [m-1]$ such that $X\subseteq Z_i$ but $X\not\subseteq Z_{i+1}$.  It follows that $g_i\in \sethom(\B[Z_i],\B)$, $g_i|_S = \pi_{j}|_S$ for some $j\in [k]$ and $Z_{i+1} = \{\bar t\in Z_i\mid g_i(\bar t)=\pi_j(\bar t)\}$. Since $X$ is good and $g_i\in \sethom(\B[X],\B)$, we have $g_i|_X=\pi_{j'}|_X$ for some $j'\in [k]$. As $S\subseteq X$, we have $\pi_{j}|_S=g_i|_S=\pi_{j'}|_S$. Since $S$ is coordinate-separating, we obtain that $j'=j$, and hence $g_i|_X=\pi_{j}|_X$. This implies that $X\subseteq Z_{i+1}$, a contradiction. 
\item There is no such $i\in [m-1]$. Then, $S\subseteq X\subseteq Z_m$. We have that $g_m\in \sethom(\B[Z_m],\B)$ and $g_m|_S\notin\{\pi_1|_S,\dots\pi_k|_S\}$. We obtain that $g_m|_X\in \sethom(\B[X],\B)$ and $g_m|_X\notin\{\pi_1|_X,\dots,\pi_k|_X\}$, which contradicts the fact that $X$ is good. 
\end{itemize}

Assume now that there is no good subset $X\subseteq B^k$ such that $S\subseteq X$. We can define an $S$-elimination order iteratively. Starting with  $Z_1=B^k$, take $i\geq 1$. We maintain the invariant that $S\subseteq Z_i$. The set $Z_i$ cannot be good. Hence, there is a homomorphism $g_i\in \sethom(\B[Z_i],\B)$ such that $g_i\notin\{\pi_1|_{Z_i},\dots,\pi_k|_{Z_i}\}$. We have two cases:

\begin{itemize}
\item[(1)] $g_i|_S\notin\{\pi_1|_S,\dots,\pi_k|_S\}$ holds. This terminates the elimination order $g_1,\dots,g_m$ with $m=i$.  
\item[(2)] $g_i|_S= \pi_j|_S$ for some $j\in [k]$. Since $g_i\neq \pi_j|_{Z_i}$, we can define 
$$Z_{i+1}=\{\bar t\in Z_i\mid g_i(\bar t)= \pi_j(\bar t)\},$$
and obtain $S\subseteq Z_{i+1}\subsetneq Z_i$. 
\end{itemize}
After a finite number of steps, we must reach case (1). Indeed, if for some $i\geq 1$ we reach $Z_i=S$, then it must be the case that there is a homomorphism $g_i\in \sethom(\B[Z_i],\B)$ such that $g_i\notin\{\pi_1|_{Z_i},\dots,\pi_k|_{Z_i}\}$. Otherwise, $S$ would be good, which is a contradiction. 

\subsection{Additional Details for Section~\ref{sec:alg-general}}
\label{app:sec-alg-general}

Here we explain how to solve a general instance $$I \ = \ 
\{(\B_1,k_1),\dots,(\B_n,k_n),(\N_1,0),\dots,(\N_p,0)\}$$ 
of $\homcountreal$, where $n>0$, $k_i>0$ for every $i\in [n]$ and $p\geq 0$. Recall the definition of the product
\[
\Pp \ = \ \prod_{i=1}^{n} \B_i^{\times k_i}.
\]

\paragraph{\bf The border case $k_i=1$.}

First, consider the border case when $k_i=1$ for every $i\in [n]$. In this case, $\Pp=\B_1\times\cdots \times\B_n$.  
We can extend the notion of elimination order from Section~\ref{sec:alg-one-structure-k1}. 
An \emph{elimination order} for $I$ is a sequence of
mappings $g_1,\dots,g_m$, with $m\geq 1$, such that, starting
with $Z_1=P$, for every $i\in[m-1]$,
\[
g_i\in\sethom(\Pp[Z_i],\B_r), \qquad \text{for some $r\in [n]$}
\qquad \text{and}  \qquad
Z_{i+1}:=\{\bar b\in Z_i\mid g_i(\bar b)=\pi_{r,1}(\bar b)\}\subsetneq Z_i.
 \]
 Moreover, we have $Z_{m}=\emptyset$ and $g_m=\emptyset$; or $g_{m}\in \sethom(\Pp[Z_{m}],\N_\ell)$ for some $\ell\in[p]$. 

\begin{proposition}
\label{prop:border-case}
There is no good subset of $P$ if and only if there is an elimination order for $I$.
\end{proposition}

\begin{proof}
Suppose first that there is a good set $X\subseteq P$. Towards a contradiction, 
suppose that $I$ admits an elimination order $g_1,\dots,g_m$, for $m\geq 1$. 
For each $i\in[m]$, define $Z_i$ as in the definition of an elimination order. We have two cases:
\begin{itemize}
\item There is $i\in [m-1]$ such that $X\subseteq Z_i$ but $X\not\subseteq Z_{i+1}$. It follows that $g_i\in \sethom(\Pp[Z_i],\B_r)$, for some $r\in [n]$, and $Z_{i+1}=\{\bar b\in Z_i\mid g_i(\bar b)=\pi_{r,1}(\bar b)\}$. Since $X\not\subseteq Z_{i+1}$, there is $\bar x\in X$ such that $g_i(\bar x)\neq \pi_{r,1}(\bar x)$. In particular, $g_i|_X \neq \pi_{r,1}|_X$. As $g_i|_X$ is a homomorphism from $\Pp[X]$ to $\B_r$, this contradicts the fact that $X$ is good. 
\item There is no such $i\in [m-1]$. Then $X\subseteq Z_m$ and $g_{m}\in \sethom(\Pp[Z_{m}],\N_\ell)$ for some $\ell\in[p]$. In particular, $\Pp[X]\to N_\ell$, which contradicts the fact that $X$ is good. 
\end{itemize}

Assume now that there are no good subsets of $P$. We can define an elimination order for $I$ iteratively. Starting with  $Z_1=P$, take $i\geq 1$. The set $Z_i$ cannot be good. We have two possible cases:
\begin{enumerate}
\item[(1)] There is a homomorphism $g_i$ from $\Pp[Z_i]$ to $\N_\ell$, for some $\ell\in [p]$. This terminates the elimination order $g_1,\dots,g_m$ with $m=i$.
\item[(2)] There is a homomorphism $g_i\in \sethom(\Pp[Z_i],\B_r)$, for some $r\in [n]$, such that $g_i\neq \pi_{r,1}|_{Z_i}$. Define $Z_{i+1}:=\{\bar b\in Z_i\mid g_i(\bar b)=\pi_{r,1}(\bar b)\}$. It holds that $Z_{i+1}\subsetneq Z_i$ as required. 
\end{enumerate}
After a finite number of steps, either we reach case (1) or $Z_i$ becomes empty. In any case we obtain an elimination order. 
\end{proof}

Proposition~\ref{prop:border-case} directly implies the required complexity upper bounds from Theorem~\ref{theo:upper-bound-bagset}.

\medskip

\paragraph{\bf The main case.} Suppose now that $k_i\geq 2$, for some $i\in[n]$. Fix a coordinate-separating subset  $S\subseteq P$. 
We extend the notion of $S$-elimination order from Section~\ref{sec:alg-one-structure-kgeq2}. 
An \emph{$S$-elimination order} for $I$ is a sequence  $(r_1,g_1),\dots,(r_m,g_m)$, with $m\geq 1$, where $g_1,\dots,g_m$ are mappings and $r_1,\dots,r_m\in [n]$, such that, starting
with $Z_1=P$, for every $i\in[m-1]$,
\begin{enumerate}
\item[(1)] $g_i\in\sethom(\Pp[Z_i],\B_{r_i})$, and
\item[(2)] $g_i|_S=\pi_{r_i,j}|_S$ for some $j\in[k_{r_i}]$
and $Z_{i+1}:=\{\bar t\in Z_i\mid g_i(\bar t)=\pi_{r_i,j}(\bar t)\}\subsetneq Z_i$.
\end{enumerate}
Moreover, either we have 
\begin{itemize}
\item  $g_m\in\sethom(\Pp[Z_m],\B_{r_m})$ and $g_m|_S\notin\{\pi_{r_m,1}|_S,\dots,\pi_{r,k_{r_m}}|_S\}$; or
\item $g_m\in \sethom(\Pp[Z_m],\N_\ell)$ for some $\ell\in [p]$.
\end{itemize}

\begin{proposition}
\label{prop:main-case}
Let $S\subseteq P$ be coordinate-separating. There is no good
subset of $P$ containing $S$ if and only if there exists an
$S$-elimination order for $I$.
\end{proposition}

\begin{proof}
Suppose first that there is a good subset $X\subseteq P$ such that $S\subseteq X$. Towards a contradiction, 
suppose that there is an $S$-elimination order $(r_1,g_1),\dots,(r_m,g_m)$, for $m\geq 1$. 
For each $i\in[m]$, define $Z_i$ as in the definition of an $S$-elimination order. 
We have two cases:
\begin{itemize}
\item There is $i\in [m-1]$ such that $X\subseteq Z_i$ but $X\not\subseteq Z_{i+1}$.  It follows that $g_i\in \sethom(\Pp[Z_i],\B_{r_i})$, $g_i|_S = \pi_{r_i,j}|_S$ for some $j\in [k_{r_i}]$ and $Z_{i+1} = \{\bar t\in Z_i\mid g_i(\bar t)=\pi_{r_i,j}(\bar t)\}$. Since $X$ is good and $g_i\in \sethom(\Pp[X],\B_{r_i})$, we have $g_i|_X=\pi_{r_i,j'}|_X$ for some $j'\in [k_{r_i}]$. As $S\subseteq X$, we have $\pi_{r_i,j}|_S=g_i|_S=\pi_{r_i,j'}|_S$. Since $S$ is coordinate-separating, we obtain that $j'=j$, and hence $g_i|_X=\pi_{r_i,j}|_X$. This implies that $X\subseteq Z_{i+1}$, a contradiction. 
\item There is no such $i\in [m-1]$. We have two sub-cases:
\begin{itemize}
\item $S\subseteq X\subseteq Z_m$, $g_m\in\sethom(\Pp[Z_m],\B_{r_m})$ and $g_m|_S\notin\{\pi_{r_m,1}|_S,\dots,\pi_{r,k_{r_m}}|_S\}$. We obtain that $g_m|_X\in \sethom(\Pp[X],\B_{r_m})$ and $g_m|_X\notin\{\pi_{r_m,1}|_X,\dots,\pi_{r_m,k_{r_m}}|_X\}$, which contradicts the fact that $X$ is good. 
\item $S\subseteq X\subseteq Z_m$ and $g_m\in \sethom(\Pp[Z_m],\N_\ell)$ for some $\ell\in [p]$. This implies that $\Pp[X]\to \N_\ell$; a contradiction with the fact that $X$ is good. 
\end{itemize}

\end{itemize}

Assume now that there is no good subset $X\subseteq P$ such that $S\subseteq X$. We can define an $S$-elimination order iteratively. Starting with  $Z_1=P$, take $i\geq 1$. We maintain the invariant that $S\subseteq Z_i$. The set $Z_i$ cannot be good. We have two cases:
\begin{enumerate}
\item[(1)] There is $g_i\in \sethom(\Pp[Z_i],\N_\ell)$ for some $\ell\in [p]$. This terminates the elimination order $(r_1,g_1),\dots,(r_m,g_m)$ with $m=i$. Here we set $r_i\in [n]$ arbitrarily. 
\item[(2)]  There is an index $r_i\in[n]$ and a homomorphism $g_i\in \sethom(\Pp[Z_i],\B_{r_i})$ such that $g_i\notin\{\pi_{r_i,1}|_{Z_i},\dots,\pi_{r_i,k_{r_i}}|_{Z_i}\}$. We have two sub-cases:
\begin{enumerate}
\item[(a)] $g_i|_S\notin\{\pi_{r_i,1}|_S,\dots,\pi_{r_i,k_{r_i}}|_S\}$ holds. This terminates the elimination order $(r_1,g_1),\dots,(r_m,g_m)$ with $m=i$.  
\item[(b)]  $g_i|_S= \pi_{r_i,j}|_S$ for some $j\in [k_{r_i}]$. Since $g_i\neq \pi_{r_i,j}|_{Z_i}$, we can define 
$$Z_{i+1}=\{\bar t\in Z_i\mid g_i(\bar t)= \pi_{r_i,j}(\bar t)\},$$
and obtain $S\subseteq Z_{i+1}\subsetneq Z_i$. 
\end{enumerate}
\end{enumerate}

After a finite number of steps, we must reach case (1) or (2.a). Indeed, if we never reach (1) or (2.a), then for some $i\geq 1$ we obtain $Z_i=S$. The fact that neither (1) nor (2.a) holds would imply that $S$ is good, a contradiction. 
\end{proof}

Note that any good set $X\subseteq P$ contains a coordinate-separating subset $S$ such that $|S|\leq K=\sum_{i=1}^{n}{k_i\choose 2}$. Indeed, for each $i\in [n]$ and $j\neq j'\in [k_i]$, we pick $\bar t\in X$ with $\pi_{i,j}(\bar t)\neq \pi_{i,j'}(\bar t)$. Then, the following proposition follows directly from Proposition~\ref{prop:main-case} and Proposition~\ref{prop:char-real-products}:

\begin{corollary}
\label{coro:elim-k-general}
The instance $I$ is not realizable if and only if every
coordinate-separating set $S\subseteq P$ of size at most $K=\sum_{i=1}^{n}{k_i\choose 2}$ admits an $S$-elimination order.
\end{corollary}

This yields our desired upper bounds in the general case. 
To certify nonrealizability, guess and verify an
$S$-elimination order for every coordinate-separating $S\subseteq P$ with
$|S|\leq K$. If $b=\max\{|B_i|\mid i\in[n]\}$, then the number of subsets $S\subseteq P$ with
$|S|\leq K$ is $O(b^{K^2})$. 
This is exponential if the counts are given in unary and doubly exponential
if they are given in binary. Also, the size of  each $S$-elimination order is at most $b^K$. 
 Thus, we obtain the upper bounds $\coNEXP$ and $\coNtwoEXP$ from Theorem~\ref{theo:upper-bound-bagset}.\footnote{The main reason we consider the border case $k_i=1$ is the following. If we directly apply the main case, and in particular Corollary~\ref{coro:elim-k-general}, then we need to allow the empty set to be coordinate-separating, which can only happen in this case. This would require  adding an additional terminal condition in the definition of an $S$-elimination order of $I$. To keep this definition as simple as possible, we handle the border case separately as a simple extension of the case from Section~\ref{sec:alg-one-structure-k1}.}

\section{Bag-set semantics: lower bounds (full version)}\label{app:bag-set-lower}

\begingroup
\newcommand{\bits}{\{0,1\}}
\newcommand{\Loc}{\mathbf{Loc}}
\newcommand{\Grid}{\mathbf{Grid}_n}
\newcommand{\Tile}{\mathbf{Tile}}
\newcommand{\MarkerChoice}{\mathbf{MarkerChoice}}
\newcommand{\EmptyMarker}{\mathbf{EmptyMarker}}
\newcommand{\Agreement}{\mathbf{Agreement}}
\newcommand{\AgreementPlus}{\mathbf{Agreement}^{+}}
\newcommand{\CG}{\mathbf{CG}}
\newcommand{\Target}{\mathbf{Target}}

\subsection{Problem, source problem, and reduction plan}

This appendix provides the complete formal constructions and proofs omitted from Section~\ref{sec:bag-set-lower}, establishing Theorem~\ref{thm:main} and Corollary~\ref{cor:large-realizers}. As noted in Section~\ref{sec:bag-set-lower}, Corollary~\ref{cor:fitting-lower} and the CQ-fitting bound in Corollary~\ref{cor:large-realizers} follow directly from the $\homcountreal$ results by item~(2) of Proposition~\ref{prop:equiv-hom-count-fitting}.

Throughout this section, we focus on the \emph{single-target} restriction of $\homcountreal$: given a relational structure $\B$ and a positive integer $k$ encoded in unary or binary, decide whether there exists a relational structure $\A$ such that $\nhom(\A,\B)=k$. We recall Theorem~\ref{thm:main} for convenience.

\thmmain*

As described in Section~\ref{sec:bag-set-lower}, we reduce from the complement of torus tiling. Recall that a \emph{tiling system} is a triple $\Delta=(\Theta,H,V)$, where $\Theta$ is a finite nonempty set of tiles and $H,V\subseteq\Theta^2$ are horizontal and vertical compatibility relations, and a \emph{$\Delta$-tiling of the torus} $(\mathbb Z/N\mathbb Z)^2$ ($N\geq 2$) is a map $\tau\colon(\mathbb Z/N\mathbb Z)^2\to\Theta$ such that $(\tau(x,y),\tau(x+1,y))\in H$ and $(\tau(x,y),\tau(x,y+1))\in V$ for all $x,y\in\mathbb Z/N\mathbb Z$ (with addition modulo $N$). When such a tiling exists, we say that $\Delta$ \emph{tiles the $N\times N$ torus}. Our starting point is Proposition~\ref{lem:source-scales}, which specializes Stietel's bounded tiling result~\cite[Proposition~2.2.9]{Stietel2023} (see also Jung and Ko{\l}odziejski~\cite[p.~6:19]{JungKolodziejski2026} for the exponential torus).

Fix a tiling system $\Delta=(\Theta,H,V)$ and an integer $n\ge 3$, and set $I:=\bits^n$, $M:=|I|=2^n$, and $N:=2^M$. Given $(\Delta,n)$, the reduction outputs a pair $(\Target,k_n)$ whose construction has four parts:
\begin{enumerate}
\item We define an \emph{implicit grid product} $\Grid=\prod_{\alpha\in I}\Loc_\alpha$, whose address elements represent the $N^2$ torus positions. We call $\Grid$ \emph{implicit} because its domain has size $9^M$ (and the number of factors $M=2^n$ is itself exponential in $n$), so a polynomial-time reduction cannot construct $\Grid$ explicitly; instead, $\Grid$ serves solely as a reference structure in the correctness proof (Section~\ref{app:sec:grid-product}).
\item We construct a polynomial-size target $\Tile$ such that $\Grid\to\Tile$ if and only if $\Delta$ tiles the $N\times N$ torus (Section~\ref{app:sec:tiling-target}).
\item We construct a polynomial-size counting gadget $\CG$ and an integer $\Phi_0$ such that every connected structure $\A$ with $\nhom(\A,\CG)=\Phi_0$ satisfies $\A\to\Grid$ and $\A\not\to\Tile$ (Section~\ref{app:sec:counting-gadget}).
\item Finally, we wrap $\CG$ into $\Target:=(\FullSingleton\oplus\CG)^{\oplus 2}$ and choose $k_n:=2(1+\Phi_0)$ so that any structure $\A$ with $\nhom(\A,\Target)=k_n$ is forced to be connected and satisfy $\nhom(\A,\CG)=\Phi_0$ (Section~\ref{app:sec:putting-together}).
\end{enumerate}
Together, these four parts yield the equivalence
\[
 \Delta\text{ does not tile the }N\times N\text{ torus}
 \quad\Longleftrightarrow\quad
 \exists\A\;\nhom(\A,\Target)=k_n.
\]

\paragraph{\bf Relation to the set-semantics construction.}
Our construction is inspired by the product-homomorphism encoding of ten Cate and Dalmau~\cite[Section~3.1]{tenCateD15}, which under set semantics forces $\A\to\Grid$ and $\A\not\to\Tile$ by supplying $M$ positive examples $\Loc_\alpha$ ($\alpha\in I$) and one negative example $\Tile$. Two obstacles prevent a direct adaptation here. First, in the binary case there are $2^m$ factors for a unary parameter $m$, so a polynomial-time reduction can neither list all $M$ factors $\Loc_\alpha$ nor allocate $M$ separate carry relations as in~\cite{tenCateD15}. Second, single-target $\homcountreal$ provides no negative examples and only a single target structure $\Target$ with one prescribed count $k_n$. To overcome the first obstacle, we encode carry positions inside $\Grid$ via comparison elements built bit by bit from two ternary relations $\mathsf{Extend}_0$ and $\mathsf{Extend}_1$ (see Section~\ref{app:sec:grid-product} and Lemma~\ref{app:lem:successor}). We combine this with classic insights on \emph{strongly rigid} relations due to Rosenberg~\cite{Rosenberg1973}, which additionally force $\nhom(\Grid,\Loc)=M$. To overcome the second, the gadget $\CG$ combines an agreement product with marker-consistency tests to compress all $M$ factor conditions and the non-homomorphism condition $\A\not\to\Tile$ into the single integer $\Phi_0$.

\subsection{The Grid Product}\label{app:sec:grid-product}


We use the signature
\[
 \sigma_n=
 \{P_1,\ldots,P_n,\mathsf{CmpRoot},
   \mathsf{Rig},\mathsf{Conn},W_H,W_V,
   \mathsf{Extend}_0,\mathsf{Extend}_1,
   \mathsf{Hor},\mathsf{Ver}\}.
\]
The predicates $P_i$ and $\mathsf{CmpRoot}$ are unary; $\mathsf{Rig}$, $\mathsf{Conn}$, $W_H$, and $W_V$ are binary; and the four remaining relations are ternary. The predicates $P_i$ single out the $n$ marker functions encoding factor labels in the product, $\mathsf{Rig}$ restricts homomorphisms out of the product to coordinate projections, and $\mathsf{Conn}$ ensures connectivity. Roughly speaking, each torus coordinate $x \in \{0,\dots,N-1\}$ is represented in $\Grid$ by its $M$-bit binary expansion across the $M$ factors. Incrementing $x$ to $x+1$ requires identifying the carry position (the rightmost $0$-bit of $x$), flipping it to $1$, and resetting all less significant bits to $0$. The ternary relations $\mathsf{Hor}$ and $\mathsf{Ver}$ verify such horizontal and vertical $+1$ steps using dedicated ``comparison elements'' in their third argument that point to the carry position, while $\mathsf{Extend}_0$ and $\mathsf{Extend}_1$ inductively construct these comparison elements bit by bit. Finally, $W_H$ and $W_V$ encode the wrap-around edges from $N-1$ back to $0$.

All $M$ factors $\Loc_\alpha$ ($\alpha\in I$) of $\Grid$ share the same nine-element domain $S$ and the same non-marker relations, differing only in the unary predicates $P_1,\dots,P_n$. We therefore first define a single base structure $\Loc$ on $S$ (in which $P_i^{\Loc}=\bits$ is unrestricted), and then obtain each factor $\Loc_\alpha$ by restricting $P_i$ to $\{\alpha_i\}$. The domain of $\Loc$ (and of each factor $\Loc_\alpha$) is the nine-element disjoint union
\[
 S=S_{\mathrm{bit}}\mathbin{\dot\cup}S_{\mathrm{cmp}}\mathbin{\dot\cup}S_{\mathrm{addr}},
\]
where
\[
 S_{\mathrm{bit}}=\bits,
 \qquad
 S_{\mathrm{cmp}}=\{\mathsf L,\mathsf E,\mathsf G\},
 \qquad
 S_{\mathrm{addr}}=\{\langle a,b\rangle\mid a,b\in\bits\}.
\]
The symbols $\mathsf L,\mathsf E,\mathsf G$ stand for ``less than'', ``equal'', and ``greater than''.

To control the homomorphisms from $\Grid$ to $\Loc$, we use strong rigidity. A map $f\colon S^J\to S$, where $J$ is a nonempty finite index set, \emph{preserves} a binary relation $R\subseteq S^2$ if, for all $x,y\in S^J$,
\[
 (x_j,y_j)\in R\text{ for every }j\in J
 \quad\Longrightarrow\quad
 (f(x),f(y))\in R.
\]
The relation $R$ is \emph{strongly rigid} if, for every nonempty finite $J$, every map $f\colon S^J\to S$ preserving $R$ is a coordinate projection, meaning that there is some $j\in J$ with $f(x)=x_j$ for all $x\in S^J$. By Rosenberg's strong-rigidity theorem~\cite{Rosenberg1973}, every finite domain of size at least three admits a strongly rigid binary relation. Since $|S|=9$ is a fixed constant independent of the input $(\Delta,n)$, we can simply fix one such strongly rigid relation $R\subseteq S^2$ once and for all (for completeness, Rosenberg~\cite{Rosenberg1973} also gives an explicit construction for every finite domain of size at least three).

With this we are ready to define $\Loc$ on domain $S$. Put
\[
 \mathsf{Rig}^{\Loc}=R,
 \qquad
 \mathsf{Conn}^{\Loc}=S^2,
 \qquad
 P_i^{\Loc}=\bits\quad(i\in[n]),
 \qquad
 \mathsf{CmpRoot}^{\Loc}=\{\mathsf E\}.
\]
For $e,a\in\bits$, define the comparison update $\delta_e\colon S_{\mathrm{cmp}}\times\bits\to S_{\mathrm{cmp}}$ by
\[
 \delta_e(\mathsf L,a)=\mathsf L,
 \qquad
 \delta_e(\mathsf G,a)=\mathsf G,
 \qquad
 \delta_e(\mathsf E,a)=
 \begin{cases}
  \mathsf L,&a<e,\\
  \mathsf E,&a=e,\\
  \mathsf G,&a>e,
 \end{cases}
\]
and set
\begin{equation}\label{app:eq:local-extend}
 (s,a,s')\in\mathsf{Extend}_e^{\Loc}
 \quad\Longleftrightarrow\quad
 s\in S_{\mathrm{cmp}},\ a\in\bits,\text{ and }s'=\delta_e(s,a).
\end{equation}
The horizontal relation $\mathsf{Hor}^{\Loc}$ consists of all triples $(\langle a,b\rangle,\langle a',b'\rangle,s)\in S_{\mathrm{addr}}^2\times S_{\mathrm{cmp}}$ such that $b'=b$ and
\[
 \begin{array}{c|c}
 s&\text{condition on }a,a'\\ \hline
 \mathsf L&a'=a\\
 \mathsf E&(a,a')=(0,1)\\
 \mathsf G&(a,a')=(1,0).
 \end{array}
\]
Symmetrically, $\mathsf{Ver}^{\Loc}$ consists of all triples $(\langle a,b\rangle,\langle a',b'\rangle,s)\in S_{\mathrm{addr}}^2\times S_{\mathrm{cmp}}$ with $a'=a$ satisfying the same three conditions on $b,b'$. Finally, the wrap relations contain only pairs of address elements:
\[
 W_H^{\Loc}=\{(\langle 1,c\rangle,\langle 0,c\rangle)\mid c\in\bits\},
 \qquad
 W_V^{\Loc}=\{(\langle c,1\rangle,\langle c,0\rangle)\mid c\in\bits\}.
\]

For each coordinate label $\alpha=(\alpha_1,\dots,\alpha_n)\in I$, define the factor $\Loc_\alpha$ from $\Loc$ by keeping every non-marker relation unchanged and restricting the marker predicates to
\begin{equation}\label{app:eq:factor-markers}
 P_i^{\Loc_\alpha}=\{\alpha_i\}
 \qquad(i\in[n]).
\end{equation}
Define the grid product by
\[
 \Grid:=\prod_{\alpha\in I}\Loc_\alpha.
\]
Thus $\Grid$ has domain $S^I$, and every non-marker relation is interpreted coordinatewise. For each $i\in[n]$, define the $i$-th marker function $\gamma_i\in\bits^I$ by $\gamma_i(\alpha)=\alpha_i$. Equation~\eqref{app:eq:factor-markers} gives
\begin{equation}\label{app:eq:grid-marker}
 P_i^{\Grid}=\{\gamma_i\}\qquad(i\in[n]).
\end{equation}
Because $\mathsf{Conn}^{\Grid}=(S^I)^2$, the structure $\Grid$ is connected.

\begin{lemma}\label{app:lem:projection}
For each $\alpha\in I$, let $\pi_\alpha\colon S^I\to S$ denote the projection onto the $\alpha$-coordinate. The homomorphisms $\Grid\to\Loc$ are precisely the maps $\pi_\alpha$ for $\alpha\in I$. Consequently, $\nhom(\Grid,\Loc)=M$.
\end{lemma}

\begin{proof}
Every homomorphism $h\colon\Grid\to\Loc$ preserves $\mathsf{Rig}^{\Grid}=R^I$, so strong rigidity forces $h$ to be a coordinate projection $\pi_\alpha$ for some $\alpha\in I$. Conversely, $\pi_\alpha$ is the canonical projection $\Grid\to\Loc_\alpha$ composed with the identity homomorphism $\Loc_\alpha\to\Loc$. Hence the homomorphisms $\Grid\to\Loc$ are exactly the $M$ projections $\pi_\alpha$.
\end{proof}

\paragraph{\bf Grid positions and binary successor.}
We now identify the elements of $\Grid$ that represent the $N^2$ torus positions $(x,y)\in\{0,\dots,N-1\}^2$, and show how the relations $\mathsf{Extend}_e^{\Grid}$, $\mathsf{Hor}^{\Grid}$, and $\mathsf{Ver}^{\Grid}$ implement binary incrementation on $x$ and $y$.

Order $I=\bits^n$ lexicographically. For $x\in\{0,\dots,N-1\}$, let $(x_\alpha)_{\alpha\in I}$ be its $M$-bit binary expansion in that order, from most significant bit to least significant bit. For $x,y\in\{0,\dots,N-1\}$, define $g_{x,y}\in S_{\mathrm{addr}}^I$ by
\[
 g_{x,y}(\alpha)=\langle x_\alpha,y_\alpha\rangle\qquad(\alpha\in I).
\]
This gives a bijection between $\{0,\dots,N-1\}^2$ and $S_{\mathrm{addr}}^I$.

Let $\operatorname{cmp}(u,v)\in\{\mathsf L,\mathsf E,\mathsf G\}$ denote the lexicographic comparison of equal-length bit strings ($\mathsf L$ if $u<v$, $\mathsf E$ if $u=v$, and $\mathsf G$ if $u>v$). For $0\le j\le n$ and $p\in\bits^j$, define $c_p\in S_{\mathrm{cmp}}^I$ by
\[
 c_p(\alpha)=\operatorname{cmp}(\alpha_1\cdots\alpha_j,p)\qquad(\alpha\in I).
\]
In particular,
\begin{equation}\label{app:eq:comparison-root}
 \mathsf{CmpRoot}^{\Grid}=\{c_\varepsilon\}.
\end{equation}
The coordinates $\alpha\in I$ with $c_p(\alpha)=\mathsf E$ are precisely those extending $p$, so the map $p\mapsto c_p$ is injective. Moreover, for $0\le j<n$, $p\in\bits^j$, and $e\in\bits$, the definition of $\delta_e$ gives
\begin{equation}\label{app:eq:comparison-tree}
 (c_p,\gamma_{j+1},c_{pe})\in\mathsf{Extend}_e^{\Grid}.
\end{equation}

For $0\le x<N-1$, let $\kappa(x)\in I$ be the coordinate label of the rightmost zero in the $M$-bit expansion of $x$.

\begin{lemma}\label{app:lem:successor}
For all $x,y,x',y'\in\{0,\dots,N-1\}$ and $p\in I$,
\begin{align}
 (g_{x,y},g_{x',y'},c_p)\in\mathsf{Hor}^{\Grid}
   &\quad\Longleftrightarrow\quad
   x<N-1,\quad p=\kappa(x),\quad\text{and}\quad (x',y')=(x+1,y),
   \label{app:eq:horizontal-successor}\\
 (g_{x,y},g_{x',y'},c_p)\in\mathsf{Ver}^{\Grid}
   &\quad\Longleftrightarrow\quad
   y<N-1,\quad p=\kappa(y),\quad\text{and}\quad (x',y')=(x,y+1).
   \label{app:eq:vertical-successor}
\end{align}
\end{lemma}

\begin{proof}
For $\alpha<p$, $\alpha=p$, and $\alpha>p$, respectively, the comparison value $c_p(\alpha)$ is $\mathsf L$, $\mathsf E$, and $\mathsf G$. By the definition of $\mathsf{Hor}^{\Loc}$, the triple $(g_{x,y},g_{x',y'},c_p)$ belongs to $\mathsf{Hor}^{\Grid}$ if and only if $y'_\alpha=y_\alpha$ for every $\alpha\in I$, while $x'_\alpha=x_\alpha$ for $\alpha<p$, $(x'_p,x_p)=(1,0)$, and $(x'_\alpha,x_\alpha)=(0,1)$ for $\alpha>p$. This holds precisely when $x<N-1$, $p$ is the rightmost zero of $x$, and $(x',y')=(x+1,y)$. The proof for $\mathsf{Ver}^{\Grid}$ is symmetric.
\end{proof}

On the torus seams, $W_H^{\Grid}$ requires every bit of the first coordinate to flip from $1$ to $0$ and every bit of the second coordinate to stay fixed, and symmetrically for $W_V^{\Grid}$. Hence
\begin{equation}\label{app:eq:grid-wrap}
 W_H^{\Grid}=\{(g_{N-1,y},g_{0,y})\mid 0\le y<N\},\qquad
 W_V^{\Grid}=\{(g_{x,N-1},g_{x,0})\mid 0\le x<N\}.
\end{equation}

\begin{example}\label{app:ex:grid-successor}
Let $n=2$, so $I=\{00,01,10,11\}$ in lexicographic order, $M=4$, and $N=16$. Ordering coordinates of $S^I$ according to $I$, the two markers are
\[
 \gamma_1=(0,0,1,1),
 \qquad
 \gamma_2=(0,1,0,1).
\]
As shown on the left of Figure~\ref{app:fig:grid-carry-tile}, starting from $c_\varepsilon=(\mathsf E,\mathsf E,\mathsf E,\mathsf E)$ and applying \eqref{app:eq:comparison-tree} with $\mathsf{Extend}_0$ compares $\gamma_1$ against $0$ ($0=0\mapsto\mathsf E$ and $1>0\mapsto\mathsf G$). A second step with $\mathsf{Extend}_1$ compares $\gamma_2$ against $1$ on the two remaining $\mathsf E$-coordinates ($0<1\mapsto\mathsf L$ and $1=1\mapsto\mathsf E$) while leaving both $\mathsf G$ entries unchanged. Together, this yields
\[
 c_\varepsilon=(\mathsf E,\mathsf E,\mathsf E,\mathsf E)
 \;\xrightarrow{\mathsf{Extend}_0(\cdot,\gamma_1,\cdot)}\;
 c_0=(\mathsf E,\mathsf E,\mathsf G,\mathsf G)
 \;\xrightarrow{\mathsf{Extend}_1(\cdot,\gamma_2,\cdot)}\;
 c_{01}=(\mathsf L,\mathsf E,\mathsf G,\mathsf G),
\]
whose entries compare each coordinate $\alpha\in I$ with $01$.

Now take $x=3=(0,0,1,1)_2$, $x'=4=(0,1,0,0)_2$, and $y=0=(0,0,0,0)_2$, represented by the $4$-tuples
\[
 g_{3,0}=(\langle 0,0\rangle,\,\langle 0,0\rangle,\,\langle 1,0\rangle,\,\langle 1,0\rangle),
 \qquad
 g_{4,0}=(\langle 0,0\rangle,\,\langle 1,0\rangle,\,\langle 0,0\rangle,\,\langle 0,0\rangle).
\]
The rightmost $0$-bit of $x$ is at coordinate $\kappa(3)=01$. Using $c_{01}=(\mathsf L,\mathsf E,\mathsf G,\mathsf G)$ as the third argument, $\mathsf{Hor}^{\mathbf{Grid}_2}$ keeps coordinate $00$ ($\mathsf L$) fixed at $0$, flips coordinate $01$ ($\mathsf E$) from $0$ to $1$, resets coordinates $10,11$ ($\mathsf G$) from $1$ to $0$, and keeps every $y$-bit equal to $0$. Thus $(g_{3,0},g_{4,0},c_{01})$ is the unique $\mathsf{Hor}^{\mathbf{Grid}_2}$ triple starting at $g_{3,0}$. At $x=15=(1,1,1,1)_2$, there is no $0$-bit, so $g_{15,0}$ has no outgoing $\mathsf{Hor}^{\mathbf{Grid}_2}$ triple; instead, $W_H^{\mathbf{Grid}_2}$ contains the wrap edge $(g_{15,0},g_{0,0})$. \qed
\end{example}

\subsection{The Polynomial-Size Tiling Target}\label{app:sec:tiling-target}

We next construct a polynomial-size target $\Tile$ encoding the constraints of $\Delta$. In $\Tile$, the auxiliary element $m_i$ receives the marker $\gamma_i$, while $d_j$ records that a comparison prefix has length $j$.

The domain of $\Tile$ is the disjoint union
\[
 U:=\Theta\mathbin{\dot\cup}\{m_1,\dots,m_n\}\mathbin{\dot\cup}\{d_0,\dots,d_n\}.
\]
Interpret the unary predicates by
\[
 P_i^{\Tile}=\{m_i\}\quad(i\in[n]),
 \qquad
 \mathsf{CmpRoot}^{\Tile}=\{d_0\},
\]
and make the rigidity and connectivity relations full by setting $\mathsf{Rig}^{\Tile}=\mathsf{Conn}^{\Tile}=U^2$. We set $W_H^{\Tile}=H$ and $W_V^{\Tile}=V$, and define the three ternary relations by guarded implications (illustrated on the right of Figure~\ref{app:fig:grid-carry-tile} for the setting of Example~\ref{app:ex:grid-successor}):
\begin{align}
 (x,y,z)\in\mathsf{Extend}_e^{\Tile}
   &\quad\Longleftrightarrow\quad
   \bigl((x,y)=(d_{j-1},m_j)\text{ for some }j\in[n]\ \Longrightarrow\ z=d_j\bigr)\quad(e\in\bits),
 \label{app:eq:tile-extend}\\
 (x,y,s)\in\mathsf{Hor}^{\Tile}
   &\quad\Longleftrightarrow\quad
   \bigl(s=d_n\ \Longrightarrow\ (x,y)\in H\bigr),
 \label{app:eq:tile-hor}\\
 (x,y,s)\in\mathsf{Ver}^{\Tile}
   &\quad\Longleftrightarrow\quad
   \bigl(s=d_n\ \Longrightarrow\ (x,y)\in V\bigr).
 \label{app:eq:tile-ver}
\end{align}
Observe that $\mathsf{Extend}_0^{\Tile}$ and $\mathsf{Extend}_1^{\Tile}$ coincide because $\Tile$ tracks only prefix length, whereas keeping $\mathsf{Extend}_0$ and $\mathsf{Extend}_1$ separate in $\Loc$ is essential so that coordinatewise functionality of $\delta_e$ synchronizes the appended bit across all $M$ coordinates of $\Grid$. Note also that since $H,V\subseteq\Theta^2$, any $\mathsf{Hor}^{\Tile}$ or $\mathsf{Ver}^{\Tile}$ triple guarded by $s=d_n$ forces its first two entries into $\Theta$, whereas unguarded triples impose no constraint.

\begin{figure}[t]
\centering
\includegraphics[width=\linewidth]{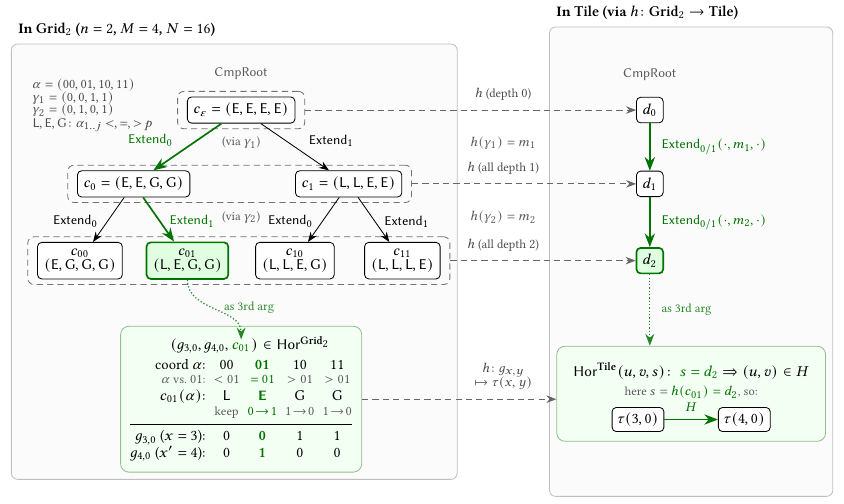}
\caption{How comparison elements verify a binary carry in
$\mathbf{Grid}_2$ and collapse onto $\Tile$ ($n=2$).
\emph{Left:} Starting from $c_\varepsilon$ and markers
$\gamma_1,\gamma_2$, $\mathsf{Extend}_0$ and
$\mathsf{Extend}_1$ build all four comparison tuples $c_p$
(recording $\alpha<,=,>p$ via $\mathsf{L},\mathsf{E},\mathsf{G}$);
leaf $c_{01}$ witnesses
$(g_{3,0},g_{4,0},c_{01})\in\mathsf{Hor}^{\mathbf{Grid}_2}$
by matching the carry at $\kappa(3)=01$
(while keeping $y'=y=0$).
\emph{Right:} Any homomorphism
$h\colon\mathbf{Grid}_2\to\Tile$ maps $\gamma_i\mapsto m_i$
and collapses each tree level $j$ onto $d_j$, so reaching $d_2$
triggers the guarded compatibility check $\mathsf{Hor}^{\Tile}$
enforcing $(\tau(3,0),\tau(4,0))\in H$.}
\label{app:fig:grid-carry-tile}
\end{figure}

With all of these observations in place we can complete the first major step of our construction.

\begin{lemma}\label{app:lem:tiling-test}
There is a homomorphism $\Grid\to\Tile$ if and only if $\Delta$ tiles the $N\times N$ torus.
\end{lemma}

\begin{proof}
Suppose first that $\tau\colon(\mathbb Z/N\mathbb Z)^2\to\Theta$ is a $\Delta$-tiling of the torus. Define $h\colon S^I\to U$ on the grid-position, marker, and comparison elements by
\begin{equation}\label{app:eq:forward-tiling-map}
 h(g_{x,y})=\tau(x,y),
 \qquad
 h(\gamma_i)=m_i,
 \qquad
 h(c_p)=d_{|p|},
\end{equation}
and map every remaining element of $S^I$ to an arbitrary fixed tile $t\in\Theta$. Because $S_{\mathrm{addr}}^I$, $S_{\mathrm{bit}}^I$, and $S_{\mathrm{cmp}}^I$ are pairwise disjoint, the markers $\gamma_1,\dots,\gamma_n$ are distinct, and $p\mapsto c_p$ is injective, $h$ is well-defined.

The unary predicates are preserved by \eqref{app:eq:grid-marker}, \eqref{app:eq:comparison-root}, and \eqref{app:eq:forward-tiling-map}, and $\mathsf{Rig}^{\Tile}$ and $\mathsf{Conn}^{\Tile}$ are full. For $(q,r,s)\in\mathsf{Extend}_e^{\Grid}$ with $(h(q),h(r))=(d_{j-1},m_j)$, definition~\eqref{app:eq:forward-tiling-map} forces $q=c_p$ with $|p|=j-1$ and $r=\gamma_j$. Coordinatewise functionality of $\delta_e$ in \eqref{app:eq:local-extend} then forces $s=c_{pe}$, so $h(s)=d_j$, satisfying \eqref{app:eq:tile-extend}. For $(q,q',s)\in\mathsf{Hor}^{\Grid}$ with $h(s)=d_n$, we must have $s=c_p$ for some $p\in I$, and the local domain restriction of $\mathsf{Hor}^{\Loc}$ forces $q,q'\in S_{\mathrm{addr}}^I$. By Lemma~\ref{app:lem:successor}, $q=g_{x,y}$ and $q'=g_{x+1,y}$ for some $x<N-1$ and $y<N$, so $(h(q),h(q'))=(\tau(x,y),\tau(x+1,y))\in H$, satisfying \eqref{app:eq:tile-hor}; the case of $\mathsf{Ver}^{\Grid}$ is symmetric. Finally, by \eqref{app:eq:grid-wrap}, $h$ maps every pair in $W_H^{\Grid}$ or $W_V^{\Grid}$ to a seam pair of $\tau$, which belongs to $H$ or $V$, respectively. Thus $h$ is a homomorphism.

Conversely, let $h\colon\Grid\to\Tile$ be a homomorphism. The unary predicates force
\begin{equation}\label{app:eq:reverse-unary-images}
 h(\gamma_i)=m_i\quad(i\in[n]),
 \qquad
 h(c_\varepsilon)=d_0.
\end{equation}
Induction on $|p|$, using \eqref{app:eq:comparison-tree} and \eqref{app:eq:tile-extend}, gives $h(c_p)=d_{|p|}$ for every $p\in\bigcup_{j=0}^{n}\bits^j$; in particular, $h(c_p)=d_n$ for every $p\in I$. By Lemma~\ref{app:lem:successor}, \eqref{app:eq:tile-hor}--\eqref{app:eq:tile-ver}, and \eqref{app:eq:grid-wrap},
\begin{align*}
 (h(g_{x,y}),h(g_{x+1,y}))&\in H\quad(x<N-1), &
 (h(g_{N-1,y}),h(g_{0,y}))&\in H,\\
 (h(g_{x,y}),h(g_{x,y+1}))&\in V\quad(y<N-1), &
 (h(g_{x,N-1}),h(g_{x,0}))&\in V,
\end{align*}
for all $x,y\in\{0,\dots,N-1\}$. Since $N>1$, every $g_{x,y}$ participates in a horizontal edge, and $H\subseteq\Theta^2$ forces $h(g_{x,y})\in\Theta$. Hence $\tau(x,y):=h(g_{x,y})$ is a $\Delta$-tiling of the $N\times N$ torus.
\end{proof}

\subsection{The Counting Gadget}\label{app:sec:counting-gadget}

We now construct a polynomial-size gadget $\CG$ and a target count $\Phi_0$ that enforce $\A\to\Grid$ and $\A\not\to\Tile$ for every connected $\A$ with $\nhom(\A,\CG)=\Phi_0$.

\paragraph{\bf Agreement and marker gadgets.}

Consider first the \emph{agreement structure} $\Agreement$ on domain $S^2$, where every non-marker relation is interpreted as in $\Loc\times\Loc$ while
\begin{equation}\label{app:eq:agreement-markers}
 P_i^{\Agreement}=\{(0,0),(1,1)\}\qquad(i\in[n]).
\end{equation}
A homomorphism $\A\to\Agreement$ is thus an ordered pair of homomorphisms $\A\to\Loc$ that agree on every element of $\bigcup_{i=1}^n P_i^{\A}$. Put $\ell(\A):=\nhom(\A,\Loc)$ and $c(\A):=\nhom(\A,\Agreement)$. Since every diagonal pair $(h,h)$ belongs to $\sethom(\A,\Agreement)$, we have
\begin{equation}\label{app:eq:c-ge-ell}
 c(\A)\ge\ell(\A).
\end{equation}

When every marker $P_i^{\A}$ is nonempty and no homomorphism $\A\to\Loc$ maps elements of the same $P_i^{\A}$ to both $0$ and $1$, each homomorphism lands in a unique factor $\Loc_\alpha$ ($\alpha\in I$), partitioning $\sethom(\A,\Loc)$ across the $M$ factors. Writing $x_\alpha:=\nhom(\A,\Loc_\alpha)$ then gives $\ell(\A)=\sum_{\alpha\in I}x_\alpha$ and $c(\A)=\sum_{\alpha\in I}x_\alpha^2$, so pinning $\ell(\A)=c(\A)=M$ forces $\sum_{\alpha\in I}x_\alpha(x_\alpha-1)=0$ and hence $x_\alpha=1$ for every $\alpha\in I$ (as in $\Grid$, where $\ell(\Grid)=c(\Grid)=M$). Without those marker conditions, however, $\ell(\A)=c(\A)=M$ alone is not enough to force $\A\to\Grid$, because a structure $\A$ could have $M$ homomorphisms to $\Loc$ that either split some predicate $P_i^{\A}$ across $0$ and $1$ (and hence map to no $\Loc_\alpha$) or leave some $P_i^{\A}$ empty. To rule out both \emph{split markers} and \emph{empty markers}, we introduce two auxiliary gadgets.

For $i\in[n]$ and $e\in\bits$, let $\Loc_{i,e}$ be obtained from $\Loc$ by replacing $P_i^{\Loc}=\bits$ with $P_i^{\Loc_{i,e}}=\{e\}$ and leaving all other relations unchanged. Define
\[
 \MarkerChoice:=\bigoplus_{i=1}^{n}(\Loc_{i,0}\oplus\Loc_{i,1}),
\]
and set $u_i(\A):=\nhom(\A,\Loc_{i,0})+\nhom(\A,\Loc_{i,1})$ and $u(\A):=\sum_{i=1}^{n}u_i(\A)$. Since $\A$ is connected, \eqref{eq:sum} gives $u(\A)=\nhom(\A,\MarkerChoice)$. Because $\sethom(\A,\Loc_{i,0})$ and $\sethom(\A,\Loc_{i,1})$ are subsets of $\sethom(\A,\Loc)$ that are disjoint whenever $P_i^{\A}\neq\emptyset$ and both equal $\sethom(\A,\Loc)$ when $P_i^{\A}=\emptyset$, we have
\begin{equation}\label{app:eq:ui-bounds}
 u_i(\A)\le 2\ell(\A)
 \qquad\text{and}\qquad
 P_i^{\A}\neq\emptyset\ \Longrightarrow\ u_i(\A)\le\ell(\A).
\end{equation}
Note that if $P_1^{\A}=\emptyset$, then $u_1(\A)=2\ell(\A)$, which could compensate for a split-marker deficit $u_i(\A)<\ell(\A)$ in another coordinate $i$ so that $u(\A)=nM$ still holds. To exclude empty markers, let $\mathbf{Empty}_i$ be the one-element structure in which $P_i$ is empty and every other relation is full, and define
\[
 \EmptyMarker:=\bigoplus_{i=1}^{n}\mathbf{Empty}_i.
\]
The unique map from $\A$ to $\mathbf{Empty}_i$ is a homomorphism precisely when $P_i^{\A}=\emptyset$. Since $\A$ is connected, \eqref{eq:sum} gives
\begin{equation}\label{app:eq:empty-marker}
 \varepsilon(\A):=\nhom(\A,\EmptyMarker)=|\{i\in[n]\mid P_i^{\A}=\emptyset\}|,
 \qquad
 0\le\varepsilon(\A)\le n.
\end{equation}

\begin{example}\label{app:ex:gadget-loopholes}
These two failure modes arise already on small connected structures in which only $\mathsf{CmpRoot}$, $\mathsf{Conn}$, and $P_i$ are nonempty:
\begin{enumerate}
\item For $n=2$ ($M=4$), let $\A$ have domain $\{r,v_1,v_2\}$ with $\mathsf{CmpRoot}^{\A}=\{r\}$, $P_1^{\A}=\{v_1\}$, $P_2^{\A}=\{v_1,v_2\}$, and $\mathsf{Conn}^{\A}=\{(r,v_1),(r,v_2)\}$. Every homomorphism $\A\to\Loc$ maps $r\mapsto\mathsf{E}$ and sends $(v_1,v_2)$ arbitrarily to $\bits^2$, so $\ell(\A)=4$. Since $P_1^{\A}\cup P_2^{\A}=\{v_1,v_2\}$, any agreeing pair $(h,h')\in\sethom(\A,\Agreement)$ satisfies $h=h'$, so $c(\A)=4$ and $\varepsilon(\A)=0$. Yet $\nhom(\A,\Loc_{01})=\nhom(\A,\Loc_{10})=0$ because $v_1\in P_1^{\A}\cap P_2^{\A}$, so $\A\not\to\mathbf{Grid}_2$. Here $\MarkerChoice$ detects the split on $P_2^{\A}$, since $u_1(\A)=4$ and $u_2(\A)=2$ give $u(\A)=6<8=nM$.
\item For $n=3$ ($M=8$), let $\A'$ have domain $\{r,v_1,v_2,v_3\}$ with $\mathsf{CmpRoot}^{\A'}=\{r\}$, $P_1^{\A'}=\emptyset$, $P_2^{\A'}=\{v_1,v_2\}$, $P_3^{\A'}=\{v_2,v_3\}$, and $\mathsf{Conn}^{\A'}=\{(r,v_1),(r,v_2),(r,v_3)\}$. Then $\ell(\A')=c(\A')=8$, and $u(\A')=u_1(\A')+u_2(\A')+u_3(\A')=16+4+4=24=nM$, even though $\A'\not\to\mathbf{Grid}_3$ (since $v_2\in P_2^{\A'}\cap P_3^{\A'}$ forbids $\Loc_{001}$). Here $\EmptyMarker$ detects $P_1^{\A'}=\emptyset$ via $\varepsilon(\A')=1\neq 0$. \qed
\end{enumerate}
\end{example}

Define the augmented agreement structure and the counting gadget by
\begin{align}
 \AgreementPlus&:=\Agreement\oplus\Tile,
 \qquad
 z(\A):=\nhom(\A,\AgreementPlus)=c(\A)+\nhom(\A,\Tile), \label{app:eq:agreement-plus}\\
 \CG&:=\bigl((\AgreementPlus)^{\times 2}\bigr)^{\oplus n(n+1)}
       \oplus\MarkerChoice^{\oplus(n+1)}
       \oplus\EmptyMarker. \label{app:eq:counting-gadget}
\end{align}
By \eqref{eq:product} and \eqref{eq:sum}, every connected structure $\A$ satisfies
\begin{equation}\label{app:eq:counting-identity}
 \nhom(\A,\CG)=n(n+1)\,z(\A)^2+(n+1)\,u(\A)+\varepsilon(\A).
\end{equation}
Encoding $(u(\A),\varepsilon(\A))$ in base $n+1$ avoids both a cubic power of $\AgreementPlus$ and a mixed product with $\MarkerChoice$. The quadratic term first pins $z(\A)=M$, after which reduction modulo $n+1$ separates $\varepsilon(\A)=0$ and $u(\A)=nM$, leaving no homomorphisms to $\Tile$.

\begin{figure}[t]
\centering
\includegraphics[width=\linewidth]{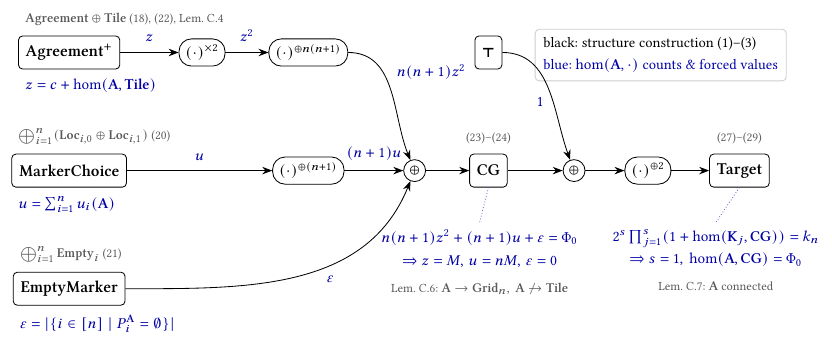}
\caption{Algebraic construction and count index for $\CG$ and
$\Target=(\FullSingleton\oplus\CG)^{\oplus 2}$.
Black boxes and operator gates show how the structures are built
from $\AgreementPlus$, $\MarkerChoice$, $\EmptyMarker$, and
$\FullSingleton$.
Blue annotations track $\nhom(\A,\cdot)$ on a connected structure
$\A$ through $\CG$ (pinned to $\Phi_0=n(n+1)(M^2+M)$ by
Lemma~\ref{app:lem:recognition}) and across connected components
$\K_1,\dots,\K_s$ at $\Target$ (pinned to $k_n=2(1+\Phi_0)$
by Lemma~\ref{app:lem:component-forcing}).}
\label{app:fig:counting-gadget}
\end{figure}

\paragraph{\bf The intended value and the recognition lemma.}

By Lemma~\ref{app:lem:projection}, $\ell(\Grid)=M$. Every homomorphism $\Grid\to\Loc_{i,e}$ preserves $R^I$ and is therefore a coordinate projection $\pi_\alpha$. Each $\pi_\alpha$ belongs to $\sethom(\Grid,\Loc_{i,0})$ if $\alpha_i=0$ and to $\sethom(\Grid,\Loc_{i,1})$ if $\alpha_i=1$, so $u_i(\Grid)=M$ for every $i\in[n]$ and $u(\Grid)=nM$. No marker $P_i^{\Grid}$ is empty, so $\varepsilon(\Grid)=0$.

A homomorphism $\Grid\to\Agreement$ yields, via the two coordinates of $S^2$, a pair of coordinate projections $(\pi_\alpha,\pi_\beta)$, which preserves \eqref{app:eq:agreement-markers} if and only if $\alpha_i=\beta_i$ for every $i\in[n]$, that is, $\alpha=\beta$. Hence $c(\Grid)=M$. If $\Delta$ does not tile the $N\times N$ torus, Lemma~\ref{app:lem:tiling-test} gives $\nhom(\Grid,\Tile)=0$ and hence $z(\Grid)=M$. Setting
\[
 \Phi_0:=n(n+1)M(M+1)=n(n+1)M^2+n(n+1)M,
\]
equation~\eqref{app:eq:counting-identity} yields
\begin{equation}\label{app:eq:negative-count-witness}
 \Delta\text{ does not tile the }N\times N\text{ torus}
 \quad\Longrightarrow\quad
 \nhom(\Grid,\CG)=\Phi_0.
\end{equation}

Conversely, achieving the count $\Phi_0$ on an arbitrary connected structure $\A$ forces every marker to be nonempty and unsplit, so the second-moment argument above yields one homomorphism into each factor $\Loc_\alpha$ while leaving none into $\Tile$.

\begin{lemma}\label{app:lem:recognition}
Let $\A$ be connected and suppose $\nhom(\A,\CG)=\Phi_0$. Then
\begin{equation}\label{app:eq:recognized-counts}
 \nhom(\A,\Loc_\alpha)=1\quad\forall\alpha\in I,
 \qquad
 \nhom(\A,\Tile)=0.
\end{equation}
In particular, $\A\to\Grid$ and $\A\not\to\Tile$.
\end{lemma}

\begin{proof}
Abbreviate $\ell=\ell(\A)$, $u=u(\A)$, $\varepsilon=\varepsilon(\A)$, $c=c(\A)$, and $z=z(\A)$. By \eqref{app:eq:c-ge-ell}, \eqref{app:eq:ui-bounds}, and \eqref{app:eq:agreement-plus}, we have $0\le\varepsilon\le n$ and $u\le 2n\ell\le 2nz$.

First, we determine $z$ using $\nhom(\A,\CG)=\Phi_0$. If $z\le M-1$, then
\begin{align*}
 \nhom(\A,\CG)
 &\le n(n+1)(M-1)^2+2n(n+1)(M-1)+n\\
 &=n(n+1)(M^2-1)+n
 =n(n+1)M^2-n^2<\Phi_0,
\end{align*}
a contradiction. If $z\ge M+1$, then $\nhom(\A,\CG)\ge n(n+1)(M+1)^2>n(n+1)(M^2+M)=\Phi_0$, again a contradiction. Therefore $z=M$.

Substituting $z=M$ into $\nhom(\A,\CG)=\Phi_0$ gives $(n+1)(u-nM)+\varepsilon=0$. Since $0\le\varepsilon\le n$, reduction modulo $n+1$ forces $\varepsilon=0$ and $u=nM$. Because $\varepsilon=0$, every marker $P_i^{\A}$ is nonempty, so \eqref{app:eq:ui-bounds} and $\ell\le c\le z=M$ yield
\[
 nM=u=\sum_{i=1}^{n}u_i(\A)\le n\ell\le nc\le nM.
\]
All inequalities are equalities, so $\ell=c=M$, $\nhom(\A,\Tile)=z-c=0$, and $u_i(\A)=M$ for every $i\in[n]$.

Put $\mathcal H:=\sethom(\A,\Loc)$. Since $P_i^{\A}\neq\emptyset$ for each $i\in[n]$, the sets $\sethom(\A,\Loc_{i,0})$ and $\sethom(\A,\Loc_{i,1})$ are disjoint subsets of $\mathcal H$ whose cardinalities sum to $u_i(\A)=M=|\mathcal H|$, so they partition $\mathcal H$. Let $\lambda_i(h)\in\bits$ be the unique bit with $h\in\sethom(\A,\Loc_{i,\lambda_i(h)})$, and set $\lambda(h):=(\lambda_1(h),\dots,\lambda_n(h))\in I$. For $\alpha\in I$, put $x_\alpha:=|\{h\in\mathcal H\mid\lambda(h)=\alpha\}|$. A map $h\in\mathcal H$ satisfies $\lambda(h)=\alpha$ if and only if $h\in\sethom(\A,\Loc_\alpha)$, and a homomorphism $\A\to\Agreement$ is an ordered pair $(h,h')\in\mathcal H^2$ with $\lambda(h)=\lambda(h')$. Consequently,
\[
 M=\ell=\sum_{\alpha\in I}x_\alpha,
 \qquad
 M=c=\sum_{\alpha\in I}x_\alpha^2,
\]
and subtracting gives $\sum_{\alpha\in I}x_\alpha(x_\alpha-1)=0$. Since each $x_\alpha$ is a nonnegative integer, every $x_\alpha$ is $0$ or $1$; since there are $|I|=M$ labels summing to $M$, we conclude that $\nhom(\A,\Loc_\alpha)=x_\alpha=1$ for every $\alpha\in I$. This establishes \eqref{app:eq:recognized-counts}. Finally, the unique homomorphisms $h_\alpha\colon\A\to\Loc_\alpha$ ($\alpha\in I$) induce a homomorphism $\A\to\prod_{\alpha\in I}\Loc_\alpha=\Grid$, while $\nhom(\A,\Tile)=0$ means $\A\not\to\Tile$.
\end{proof}

\subsection{Putting Everything Together}\label{app:sec:putting-together}

Given $(\Delta,n)$, the reduction constructs the structures above and outputs
\begin{equation}\label{app:eq:reduction-output}
 \Target:=(\FullSingleton\oplus\CG)^{\oplus 2},
 \qquad
 k_n:=2(1+\Phi_0)=2\bigl(1+n(n+1)M(M+1)\bigr).
\end{equation}
For any connected structure $\K$, equation~\eqref{eq:sum} gives
\begin{equation}\label{app:eq:connected-final-count}
 \nhom(\K,\Target)=2\bigl(1+\nhom(\K,\CG)\bigr).
\end{equation}
For an arbitrary structure $\A$ with connected components $\K_1,\dots,\K_s$, equation~\eqref{eq:components} gives
\begin{equation}\label{app:eq:arbitrary-final-count}
 \nhom(\A,\Target)=2^s\prod_{j=1}^{s}\bigl(1+\nhom(\K_j,\CG)\bigr).
\end{equation}

\begin{lemma}\label{app:lem:component-forcing}
If $\nhom(\A,\Target)=k_n$, then $\A$ is connected and $\nhom(\A,\CG)=\Phi_0$.
\end{lemma}

\begin{proof}
Let $\K_1,\dots,\K_s$ be the connected components of $\A$. Since $M$ is even, $\Phi_0=n(n+1)M(M+1)$ is even, so $k_n=2(1+\Phi_0)$ is divisible by $2$ but not by $4$. Equation~\eqref{app:eq:arbitrary-final-count} therefore forces $s=1$. Thus $\A$ is connected, and \eqref{app:eq:connected-final-count} gives $\nhom(\A,\CG)=\Phi_0$.
\end{proof}

\begin{proof}[Proof of Theorem~\ref{thm:main}]
We verify that the map $(\Delta,n)\mapsto(\Target,k_n)$ satisfies
\begin{equation}\label{app:eq:main-equivalence}
 \Delta\text{ does not tile the }N\times N\text{ torus}
 \quad\Longleftrightarrow\quad
 \exists\A\;\nhom(\A,\Target)=k_n.
\end{equation}
Suppose first that $\Delta$ does not tile the $N\times N$ torus. By \eqref{app:eq:negative-count-witness}, $\nhom(\Grid,\CG)=\Phi_0$. Since $\Grid$ is connected, \eqref{app:eq:connected-final-count} gives $\nhom(\Grid,\Target)=k_n$.

Conversely, suppose $\Delta$ tiles the $N\times N$ torus and $\nhom(\A,\Target)=k_n$ for some $\A$. Lemma~\ref{app:lem:component-forcing} implies that $\A$ is connected and $\nhom(\A,\CG)=\Phi_0$, so Lemma~\ref{app:lem:recognition} yields $\A\to\Grid$ and $\A\not\to\Tile$. By Lemma~\ref{app:lem:tiling-test}, tileability implies $\Grid\to\Tile$, whence $\A\to\Tile$ by composition, a contradiction. This proves \eqref{app:eq:main-equivalence}.

By Proposition~\ref{lem:source-scales}, taking $n=\log_2 m$ in the exponential case and $n=m$ in the doubly exponential case gives the claimed hardness bounds by complementation. It remains to bound the running time of the reduction. The local domain $S$ has nine elements and $U$ has $|\Theta|+2n+1$ elements, so $\AgreementPlus$ has domain size $81+|\Theta|+2n+1$, $\MarkerChoice$ has $18n$ elements, and $\EmptyMarker$ has $n$ elements. Hence $\CG$ has $O(n^2(|\Theta|+n)^2)$ elements and $\Target$ has maximum relation arity three, so all explicit tables are written in time polynomial in $|\Theta|+n$. In the $\NEXP$ case, $M=m$ is supplied in unary, so writing $k_n=2(1+n(n+1)M(M+1))$ in unary takes polynomial time. In the $\NtwoEXP$ case, $n=m$ is supplied in unary and $k_n$ has binary length $O(n+\log n)=O(n)$, again polynomial in the input size.
\end{proof}

Note that the signature $\sigma_n$ contains the $n$ marker predicates $P_1,\dots,P_n$ and is therefore not fixed, although its maximum arity is three. The construction does not establish fixed-signature hardness.

\subsection{Bounding the Size of Realizing Structures and Fitting Queries}
\label{app:sec:realizing-query-size}
A natural further question studied in the context of realizability problems is the size of a smallest realizing structure. The construction used in the complexity lower bound above also yields matching lower bounds on the size of any realizing structure (and hence, by item~(2) of Proposition~\ref{prop:equiv-hom-count-fitting}, on the size of any fitting CQ).

\begin{proof}[Proof of Corollary~\ref{cor:large-realizers}]
Fix $n\ge 3$, $M=2^n$, and $N=2^M$. Apply the reduction of Section~\ref{app:bag-set-lower} directly to the tiling system $\Delta=(\mathbb Z/3\mathbb Z,H,V)$, where $V=(\mathbb Z/3\mathbb Z)^2$ allows all vertical pairs and $H=\{(a,a+1\bmod 3)\mid a\in\mathbb Z/3\mathbb Z\}$. Any horizontal circuit of length $N$ returns to its starting tile after adding $N$ modulo $3$; since $3\nmid N$, $\Delta$ does not tile the $N\times N$ torus. By \eqref{app:eq:negative-count-witness} and \eqref{app:eq:connected-final-count}, the output $(\B_n,k_n):=(\Target,k_n)$ is realized by $\Grid$, with $|\B_n|=\Theta(n^4)$ and $k_n=2(1+n(n+1)M(M+1))=\Theta(n^2 4^n)$.

Let $\A$ be any realization of $(\B_n,k_n)$. Lemmas~\ref{app:lem:component-forcing} and~\ref{app:lem:recognition} give a homomorphism $f\colon\A\to\Grid$ and $\A\not\to\Tile$. Suppose toward a contradiction that $|A|<N$. Then some column $j\in\{0,\dots,N-1\}$ contains no grid position $g_{j,y}$ in $f(A)$. Let $\mathbf{G}'$ be the induced substructure of $\Grid$ obtained by deleting $\{g_{j,y}\mid 0\le y<N\}$ and retaining all other elements of $S^I$. Then $f$ takes values in $\mathbf{G}'$.

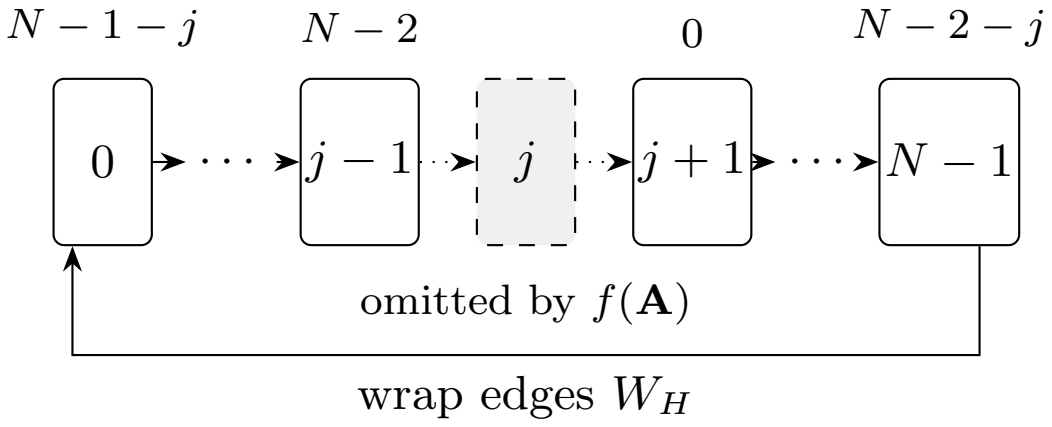
\begin{figure}[t]
\centering
\begin{tikzpicture}[
  >=Stealth,
  every node/.style={font=\footnotesize},
  col/.style={draw, rounded corners=2pt, minimum width=6.5mm, minimum height=11mm, inner sep=1pt}
]
  \node[col] (c0) at (0,0) {$0$};
  \node[font=\footnotesize] at (0.85,0) {$\cdots$};
  \node[col] (cj1) at (1.7,0) {$j-1$};
  \node[col, dashed, fill=black!6] (cj) at (2.8,0) {$j$};
  \node[col] (cj2) at (3.9,0) {$j+1$};
  \node[font=\footnotesize] at (4.75,0) {$\cdots$};
  \node[col] (cN1) at (5.6,0) {$N-1$};

  \draw[->] (c0) -- (0.55,0);
  \draw[->] (1.15,0) -- (cj1);
  \draw[->, dotted] (cj1) -- (cj);
  \draw[->, dotted] (cj) -- (cj2);
  \draw[->] (cj2) -- (4.45,0);
  \draw[->] (5.05,0) -- (cN1);
  \draw[->] (cN1.south) ++(2mm,0) -- ++(0,-0.72) -| node[pos=0.25, below] {wrap edges $W_H$} ([xshift=-2mm]c0.south);

  \node[font=\scriptsize, below=3pt of cj] {omitted by $f(\A)$};
  \node[font=\scriptsize, above=2pt of cj2] {$0$};
  \node[font=\scriptsize, above=2pt of cN1] {$N-2-j$};
  \node[font=\scriptsize, above=2pt of c0] {$N-1-j$};
  \node[font=\scriptsize, above=2pt of cj1] {$N-2$};
\end{tikzpicture}
\caption{Column-deletion argument in Corollary~\ref{cor:large-realizers}. Removing a column $j$ missed by $f(\A)$ breaks every horizontal $N$-cycle into a directed path on $N-1$ vertices (labels above show steps from $j+1$ modulo $3$), which admits a $\Delta$-tiling of $\mathbf{G}'$ into $\Tile$.}
\Description{Schematic of columns 0 through N-1 of the torus with wrap edges W_H from N-1 back to 0. Column j is dashed and omitted, breaking the cycle into a directed path starting at column j+1 and ending at column j-1.}
\label{app:fig:torus-coloring}
\end{figure}

We construct a homomorphism $h'\colon\mathbf{G}'\to\Tile$. In cyclic order, the surviving columns are $j+1,\dots,j+N-1$ modulo $N$, forming a path of $N-1$ columns under horizontal successor and $W_H$ (Figure~\ref{app:fig:torus-coloring}). Color column $j+1+t\bmod N$ ($0\le t\le N-2$) by $t\bmod 3$ in every row. Every surviving horizontal edge (including any surviving wrap edge in $W_H$) advances the color by $1\bmod 3$, and every vertical edge is allowed in $V$. On all remaining elements of $\mathbf{G}'$, define $h'$ as in \eqref{app:eq:forward-tiling-map}, sending all other auxiliary elements of $S^I$ to $0$. The unary predicates, $\mathsf{Extend}_e$, and the guarded $\mathsf{Hor}$ and $\mathsf{Ver}$ constraints are preserved exactly as in Lemma~\ref{app:lem:tiling-test}, since only surviving adjacencies occur in $\mathbf{G}'$. Composing gives $\A\to\mathbf{G}'\to\Tile$, contradicting $\A\not\to\Tile$. Hence $|A|\ge N=2^{2^n}$.

To express this bound in terms of the input encoding length $L$ of $(\B_n,k_n)$, note that $|\mathrm{enc}(\B_n)|=\operatorname{poly}(n)$. When $k_n$ is encoded in binary, $\log k_n=\Theta(n)$, so $L=\operatorname{poly}(n)$ and every realizing structure has size at least $N=2^{2^{\Omega(L^{c})}}$ for some constant $c>0$ (ruling out any $2^{\operatorname{poly}(L)}$ bound). When $k_n$ is encoded in unary, $L$ is dominated by $k_n=\Theta(n^2 M^2)=\Theta(M^2\log^2 M)$, whence $M=\Theta(\sqrt{L}/\log L)$ and every realizing structure has size at least $2^M=2^{\Omega(\sqrt{L}/\log L)}$.

Finally, applying the polynomial-time reduction $\Psi$ of Proposition~\ref{prop:equiv-hom-count-fitting}, item~(2), to $(\B_n,k_n)$ yields a solvable $\bcqfit_{bs}^{=}$ instance $\Psi(\B_n,k_n)$ consisting of a single exact positive example of size $\operatorname{poly}(L)$ for which every fitting Boolean CQ $q$ has size at least $N$, giving the same exponential and doubly exponential lower bounds for fitting CQs.
\end{proof}

By contrast, under set semantics any solvable instance with a single positive example admits a fitting CQ of size at most the size of that example.
\endgroup

\section{Additional Details for Section~\ref{sec:bag-bag}}
\label{app:bag-bag}

We provide a complete proof of Theorem~\ref{theo:upper-bound-bagbag}.

\theobagbag*

We show that $\cqfit_{bb}$ can be reduced to $\cqfit_{bs}$. 
Let $(\dE^+,\dE^-)$ be an instance of $\cqfit_{bb}$. Define an instance $(\mathcal{F}^+,\mathcal{F}^-)$ of $\cqfit_{bb}$ as follows. For each weighted example $(\wB,\bar b, \star, k)\in \dE^+\cup\dE^-$ over $\sigma$, add the weighted example $(\wB',\bar b, \star, k)$ over $\sigma$ to $\mathcal{F}^+\cup\mathcal{F}^-$, where $\wB'$ has the same domain as $\wB$ and 
\[
R^{\wB'}(\bar a) = \min\{R^{\wB}(\bar{a}), k+1\} \qquad \text{for every $R\in \sigma$ and $\bar a\in B^{\mathrm{ar}(R)}$}.
\]

This preserves fitting for every CQ. Indeed, the two structures have the
same support. If a homomorphism contributing to $q^{\wB}(\bar b)$ uses
a tuple whose weight was reduced, its contribution is at least $k+1$
in both structures, since all its other factors are positive. In that
case both output multiplicities exceed $k$. Otherwise every contribution
is unchanged. Thus both comparisons with $k$ are preserved, including
equality with zero.

From $(\mathcal{F}^+,\mathcal{F}^-)$, we define an instance $(\mathcal{G}^+,\mathcal{G}^-)$ of $\cqfit_{bs}$ such that there is a CQ fitting $(\mathcal{F}^+,\mathcal{F}^-)$ if and only if 
there is a CQ fitting $(\mathcal{G}^+,\mathcal{G}^-)$. If $\mathcal F^+$ is empty, the construction is simple: replace each weighted structure in $\mathcal{F}^-$ by its support. Hence, in the remainder of the proof, we assume that $\mathcal F^+$ is nonempty.

Let $\sigma$ be the signature of $(\mathcal{F}^+,\mathcal{F}^-)$. 
Define the signature 
\[
\tau = \{\widetilde{R}\mid R\in \sigma\},
\]
where $\mathrm{ar}(\widetilde{R}) = \mathrm{ar}(R) + 1$ for every $R\in\sigma$. 
If $\wB$ is a weighted structure over $\sigma$, then $\C$ denotes the relational structure  over $\tau$ defined as follows.  For every $R\in\sigma$ and every $\bar a\in B^{\mathrm{ar}(R)}$, if $w=R^{\wB}(\bar a)>0$, then
\[
(\bar a,c_1),\dots, (\bar a,c_w)\in \widetilde{R}^{\C}.
\]
Here $c_1,\dots,c_w$ are distinct fresh elements for each pair
$(R,\bar a)$. The domain of $\C$ consists of $B$ and all these
elements, and its relations contain exactly the tuples specified above.

Our reduction replaces each   weighted example $(\wB,\bar b,\star,k)\in \mathcal{F}^+\cup\mathcal{F}^-$ by the example $(\C, \bar b,\star,k)$, writing $k$ in unary, regardless of how $k$ is encoded in the instance $(\mathcal{F}^+,\mathcal{F}^-)$.  
Let us verify the correctness of the reduction. 

Suppose there is  a CQ $q(\bar x)$ over $\sigma$ that fits $(\mathcal{F}^+,\mathcal{F}^-)$. Take the CQ $q'(\bar x)$ over $\tau$ obtained from $q$ by replacing each occurrence of an atom
$R(\bar y)$ with $\widetilde{R}(\bar y,z)$, where $z$ is fresh for each occurrence. 
We claim that $q'$ fits $(\mathcal{G}^+,\mathcal{G}^-)$. 
Take an example $(\C, \bar b,\star,k)$ of $(\mathcal{G}^+,\mathcal{G}^-)$ obtained from an example
$(\wB,\bar b,\star,k)$ of $(\mathcal{F}^+,\mathcal{F}^-)$. Every homomorphism $g$ from $\A_{q'}$ to $\C$ with $g(\bar x) = \bar b$ is an extension of a homomorphism $h$ from $\A_q$ to $\B$ with $h(\bar x)=\bar b$. Take a homomorphism $h$ from $\A_q$ to $\B$ with
$h(\bar x)=\bar b$. For each occurrence of an atom $R(\bar y)$, there are
$R^{\wB}(h(\bar y))$ choices for its new variable $z$. The choices are
independent, even for repeated occurrences of the same atom. Hence the
number of homomorphisms from $\A_{q'}$ to $\C$ that extend $h$  is exactly
$\weight_{\wA_q,\wB}(h)$.  Summing over $h$ gives
$q'^{\C}(\bar b)=q^{\wB}(\bar b)$,
so a CQ fitting the weighted instance yields one fitting the translated
instance.

Conversely, suppose that the CQ $q'(\bar x)$ fits $(\mathcal{G}^+,\mathcal{G}^-)$. 
Since $\mathcal{G}^+\neq \emptyset$, there is $(\C,\bar b,\star,k)\in \mathcal{G}^+$ and a homomorphism $h$ from  
$\A_{q'}$ to $\C$ such that $h(\bar x)=\bar b$.
In each atom $\widetilde R(\bar y,z)$ this homomorphism $h$ sends the
variables in $\bar y$ to domain elements of the weighted structure $\wB$
and $z$ to a fresh element $c_i$. All fresh elements lie outside $B$, and
the tuple $\bar b$ consists of  elements in $B$. Thus every
variable of $q'$ occurs either only in the original coordinates or only
in the last coordinate, and all free variables in $\bar x$ are of the first kind.
Call variables of the second kind \emph{weight variables}. A given weight
variable can occur only in atoms for the same relation $\widetilde R$.

Define a CQ $q$ over $\sigma$ as follows. If two atoms $\widetilde R(\bar y,z)$ and $\widetilde R(\bar y',z)$
share a weight variable $z$, any homomorphism to a translated example
must send $\bar y$ and $\bar y'$ to the same tuple, since the value
of $z$ identifies that tuple. 
Identify corresponding variables of $\bar y$ and $\bar y'$ for every
such pair of atoms, and write $[y]$ for the resulting equivalence class
of $y$. For each distinct weight variable $z$, choose one atom
$\widetilde R(\bar y,z)$ of $q'$ and include one occurrence of
$R([\bar y])$ in $q$, where brackets apply coordinatewise. Take
$[\bar x]$ as the tuple of free variables of $q$. All atoms sharing $z$ give the same
tuple of classes, so the choice of representative does not matter.
Different weight variables contribute separate atom occurrences,
even when the resulting atoms are identical.

Take an example $(\wB,\bar b,\star,k)$ in
$(\mathcal F^+,\mathcal F^-)$ and its translation
$(\C,\bar b,\star,k)$. Every homomorphism $g$ from $\A_{q'}$ to
$\C$ with $g(\bar x)=\bar b$ respects the identifications above.
It therefore induces a homomorphism $h$ from $\A_q$ to $\B$ by
$h([y])=g(y)$, with $h([\bar x])=\bar b$. Conversely, fix such an
$h$. For each weight variable $z$ with chosen atom
$\widetilde R(\bar y,z)$, there are exactly
$R^{\wB}(h([\bar y]))$ possible values for $g(z)$, one for each
copy of $h([\bar y])$. Each choice satisfies every atom containing
$z$, since their original coordinates have been identified.
The choices for distinct weight variables are independent. As $q$
has one atom occurrence per weight variable, exactly
$\weight_{\wA_q,\wB}(h)$ homomorphisms $g$ induce $h$. Summing over
$h$ gives $q^{\wB}(\bar b)=q'^{\C}(\bar b)$. Hence $q$ fits
$(\mathcal F^+,\mathcal F^-)$.

It remains to bound the running time. In an example with target
count $k$, each listed tuple gives rise to at most $k+1$ tuples, and
writing $k$ in unary takes $O(k+1)$ symbols. Thus the translation
takes polynomial time for unary input counts and at most exponential
time for binary input counts. In both cases the resulting instance
has unary counts. By Corollary~\ref{coro:upper-bound-fitting-bs},
a negative answer can be certified in nondeterministic time
exponential in the size of that instance. This gives the claimed
$\coNEXP$ and $\coNtwoEXP$ upper bounds, respectively.

The same reduction gives the size bounds. The recovered CQ $q$ has
the same number of free variables as $q'$ and uses one shortened atom per distinct
weight variable, so its size is at most that of $q'$. When all
examples are negative, the same query fits both instances. The unary
case of Corollary~\ref{coro:bs-size-upper} therefore yields a fitting
CQ of at most exponential size for unary input counts and at most
doubly exponential size for binary input counts, whenever the
instance is solvable.

\end{document}